\documentclass[10pt]{article}
\usepackage{cmap}
\usepackage[T1]{fontenc}
\usepackage[utf8]{inputenc}
\usepackage{textcomp}
\usepackage{mathpazo}
\usepackage[scaled=0.90]{helvet}
\input{glyphtounicode}\pdfgentounicode=1
\usepackage[a4paper,left=49pt,right=49pt,top=76pt,bottom=72pt,columnsep=15pt,headheight=20pt,headsep=20pt,footskip=34pt]{geometry}
\usepackage{graphicx}
\usepackage{array}
\usepackage{multicol}
\usepackage{xcolor}
\usepackage{colortbl}
\usepackage{booktabs}
\usepackage{fancyhdr}
\usepackage{flafter}
\usepackage{microtype}
\usepackage[hyphens]{url}
\definecolor{citeblue}{RGB}{46,92,158}
\usepackage[colorlinks=true,linkcolor=citeblue,citecolor=citeblue,urlcolor=black,filecolor=black,bookmarksnumbered=false]{hyperref}
\usepackage{bookmark}
\hypersetup{pdftitle={Atmospheric hydrogen and carbon monoxide sinks as potential biosignatures on Mars},pdfauthor={Jan Spacek},pdfkeywords={Mars, hydrogen, carbon monoxide, biosignatures, aerotrophy, metabolic water, regolith diffusion, life detection}}
\DeclareRobustCommand{\upalpha}{{\usefont{U}{psy}{m}{n}a}}
\definecolor{fgray}{gray}{0.40}
\definecolor{framegray}{gray}{0.62}
\definecolor{headgray}{gray}{0.50}
\definecolor{rulegray}{gray}{0.75}
\makeatletter
\renewcommand\normalsize{\@setfontsize\normalsize{9pt}{12pt}\abovedisplayskip 8pt\belowdisplayskip 8pt}
\renewcommand\small{\@setfontsize\small{8pt}{10pt}}
\renewcommand\footnotesize{\@setfontsize\footnotesize{7.5pt}{9.5pt}}
\renewcommand\section{\@startsection{section}{1}{\z@}{11pt plus 3pt minus 2pt}{5pt}{\normalfont\sffamily\fontsize{12.5}{15}\selectfont\raggedright}}
\renewcommand\subsection{\@startsection{subsection}{2}{\z@}{9pt plus 2pt minus 1pt}{4pt}{\normalfont\sffamily\fontsize{10.5}{13}\selectfont\raggedright}}
\makeatother
\newcommand{\pagehead}{\fancyhead[L]{\sffamily\fontsize{7}{8.5}\selectfont\color{fgray}\begin{tabular}[b]{@{}l@{}}Hypothesis\\\strut\end{tabular}}%
  \fancyhead[R]{\sffamily\fontsize{7}{8.5}\selectfont\color{fgray}\begin{tabular}[b]{@{}r@{}}Testing aerotrophy on Mars\\Jan Spacek\end{tabular}}%
  \fancyfoot[C]{\sffamily\fontsize{7.5}{9}\selectfont\ifnum\value{page}<10 0\fi\thepage}%
  \fancyfoot[R]{\sffamily\fontsize{7.5}{9}\selectfont\color{citeblue}Preprint}}
\pagehead
\fancypagestyle{plain}{\fancyhf{}\pagehead}
\begin{document}
\normalsize
{\raggedright
{\sffamily\fontsize{20}{24.5}\selectfont Atmospheric hydrogen and carbon monoxide sinks as potential biosignatures on Mars\par}\vspace{9pt}
{\sffamily\fontsize{12}{15}\selectfont\color{fgray} \textbf{Jan Spacek}\par}\vspace{5pt}
{\sffamily\fontsize{7.5}{9.5}\selectfont\color{fgray}
IMPRESS Spaceworks Co., Alachua, FL, United States\par
Foundation for Applied Molecular Evolution, Alachua, FL, United States\par
Correspondence: jan.spacek@impressmars.com\par
Running title: Testing aerotrophy on Mars\par
}\vspace{12pt}
\pdfbookmark[1]{Abstract}{bm1}
{\sffamily\fontsize{10.5}{13}\selectfont Abstract\par}\vspace{4pt}
}
{\sffamily\fontsize{9}{12}\selectfont Martian soil life could persist today by aerotrophy, obtaining energy through oxidation of atmospheric H\textsubscript{2} and CO, as microorganisms in Earth's soils do. In some Antarctic desert soils these gases are the microbial communities' primary energy sources. An illustrative comparison at matched temperature and pore size gives Martian regolith about 17 times the H\textsubscript{2} delivery and 200 times the combined H\textsubscript{2} and CO chemical power of Antarctic soil. Such life leaves an atmospheric signature: on Earth, soil microorganisms account for about 73\% of atmospheric H\textsubscript{2} removal. Analogous sinks may already be reflected in the H\textsubscript{2} buildup in a recent model of the Martian atmosphere and in the lower CO abundance measured at Gale crater than retrieved from orbit. At Gale, CO is lowest in the cold, humid season and strongly correlates with daily maximum ground temperature (Pearson \textit{r} = 0.86). If the real H\textsubscript{2} inventory is steady and the other modeled rates are correct, balancing this buildup requires an additional sink of approximately 3 \texttimes{} 10\textsuperscript{8}~kg H\textsubscript{2} per Earth year, about ten times the largest uptake earlier models allowed. If the Martian sink is real and biological, the Martian biosphere may be large. Martian life would have to overcome environmental stresses beyond the demonstrated limits of life as we know it. However, evidence that these limits are universal is not very strong, and life may have evolved to survive on Mars. Mars's prolonged drying, interrupted by wetter intervals, could have provided much stronger selection and greater evolutionary opportunity for metabolism at low water activity than Earth's generally wetter environments. One scenario concentrates uptake in a transiently warmed layer a few centimeters thick, with enzymes adapted to low hydration and glycerol as an intracellular co-solvent. H\textsubscript{2} oxidation also produces water that could support cellular hydration. To search for this life, the proposed IMPRESS-derived Gungnir mission would test aerotrophy directly in shallow Martian regolith, using separate isotope-tracer incubations to measure net H\textsubscript{2} and CO oxidation and H\textsubscript{2}-dependent carbon fixation alongside abiotic controls. The network of small planetary penetrators may be deployed quickly, potentially before Tianwen-3 returns samples.\par}\vspace{6pt}
{\raggedright\sffamily\fontsize{7.5}{9.5}\selectfont\color{fgray} Keywords: Mars; hydrogen; carbon monoxide; biosignatures; aerotrophy; metabolic water; regolith diffusion; life detection\par}\vspace{14pt}
\begin{multicols}{2}
\pdfbookmark[1]{1 Hypothesis and rationale}{bm2}
\section*{1 Hypothesis and rationale}
Life on Mars is a realistic possibility (\hyperlink{ref.carrier.2020.3}{Carrier et~al., 2020}; \hyperlink{ref.hou.2025.3}{Hou et~al., 2025}). If organisms survive in shallow regolith, atmospheric gases could supply their energy. The hypothesis developed here is that Martian life evolved to consume atmospheric H\textsubscript{2} and CO, as microorganisms in Earth's soils already do. Harvesting energy from atmospheric trace gases has been termed aerotrophy (\hyperlink{ref.bay.2025.3}{Bay et~al., 2025}; \hyperlink{ref.soom.2025.3}{Soom et~al., 2025}).

This metabolism can support an ecosystem: H\textsubscript{2} and CO are the main energy sources that support primary production by microbial communities in some Antarctic desert soils (\hyperlink{ref.ji.2017.3}{Ji et~al., 2017}). The Martian atmosphere could supply shallow regolith with about 17 times as much H\textsubscript{2} and 200 times as much combined H\textsubscript{2} and CO chemical power as Antarctic soil receives at matched temperature and pore size (Section 3). H\textsubscript{2} oxidation also produces water that could contribute to cellular hydration. Known terrestrial water-activity limits need not be universal; life on dry Mars may have evolved abilities not demonstrated in terrestrial cells (Section 5).

The proposed Gungnir mission could find this metabolism directly, potentially before China's Tianwen-3 returns samples to Earth, as planned for 2031. Its IMPRESS-derived planetary penetrators would test regolith 1–5~cm below the surface, tracing labeled H\textsubscript{2} and CO into their products alongside abiotic controls (Section 9). This test would remain worthwhile even if the metabolism's global effect were too small to detect.

Only Viking, in 1976, was dedicated to searching Mars for extant life (\hyperlink{ref.benner.2026.3}{Benner et~al., 2026}; \hyperlink{ref.carrier.2026.3}{Carrier et~al., 2026}). The ExoMars Rosalind Franklin rover, planned for launch in 2028, has the stated goal of searching for signs of past or present life (\hyperlink{ref.nasascienceeditorialteam.2026.1}{NASA Science Editorial Team, 2026}). The Mars Exploration Program Analysis Group (MEPAG) recommends field tests that establish detection limits where biomass and activity are low (\hyperlink{ref.carrier.2026.3}{Carrier et~al., 2026}). Published results do not establish what cell density a null result from the full ExoMars payload could exclude. In laboratory tests that mimicked the flash-pyrolysis and derivatization modes of the rover's Mars Organic Molecule Analyzer, most samples from Red Stone, an inhabited site in the Atacama Desert, contained organic levels below its detection limits (\hyperlink{ref.azuabustos.2023.3}{Azua-Bustos et~al., 2023}). Thus, Tianwen-3 sample return may be the first mission to find extant Martian life, in the samples brought back to Earth (\hyperlink{ref.hou.2025.3}{Hou et~al., 2025}).

The expert call to search for extant life on Mars, supported by over 65 cosigners (\hyperlink{ref.stoker.2021.3}{Stoker et~al., 2021}), has been strengthened by several recent observations. Jezero mudstones contain mineral associations interpreted as potential ancient biosignatures, although their origin is unresolved (\hyperlink{ref.hurowitz.2025.3}{Hurowitz et~al., 2025}). For long-chain alkanes detected in Gale mudstone, reconstructed pre-irradiation abundances challenge common abiotic delivery mechanisms; proposed sources include transported hydrothermal organics and a hypothetical ancient biosphere (\hyperlink{ref.pavlov.2026.3}{Pavlov et~al., 2026}). In Neretva Vallis, nickel was enriched, mainly in iron sulfides and their weathering products near organic matter, and reached about 1.1~wt\%, the highest concentration yet measured in Martian bedrock; few processes can enrich nickel to such levels (\hyperlink{ref.manelski.2026.3}{Manelski et~al., 2026}). Nickel, alone or with iron, is essential to many microbial enzymes, including [NiFe]-hydrogenases (\hyperlink{ref.greening.2014.3}{Greening et~al., 2014}; \hyperlink{ref.manelski.2026.3}{Manelski et~al., 2026}). A recent reanalysis of Viking's carbon assimilation experiment finds its treatment-response pattern consistent with biology and not fully reproduced by the abiotic mechanisms examined (\hyperlink{ref.spacek.2026a.3}{Spacek et~al., 2026a}). If life ever existed on Mars, its slowly changing climate may have provided opportunities for gradual evolution and persistence in protected environments (\hyperlink{ref.ehlmann.2026.2}{Ehlmann and Wordsworth, 2026}). 

The aerotrophy hypothesis proposed here is that soil life obtains energy by oxidizing atmospheric H\textsubscript{2} and CO. A large global sink, activity concentrated in a shallow warm layer and a glycerol-rich cytoplasm are separate extensions, each requiring additional tests. None is required for a local metabolic experiment. The hypothesis predicts that H\textsubscript{2}, CO and O\textsubscript{2} decrease toward the ground, by amounts set by uptake and mixing (Figure 1); the relative O\textsubscript{2} depletion from H\textsubscript{2} oxidation alone would be small because O\textsubscript{2} is about 100 times as abundant as H\textsubscript{2} on Mars. The following sections review the terrestrial precedent, assess gas delivery, conditional global budgets and adaptations to cold and dryness, examine the separate Viking and Gale evidence and abiotic alternatives, and then develop the assays and controls.

\begin{figure*}[tbp]
\centering\fcolorbox{framegray}{white}{\begin{minipage}{\dimexpr\textwidth-2\fboxsep-2\fboxrule\relax}
\centering\includegraphics[width=475.2pt]{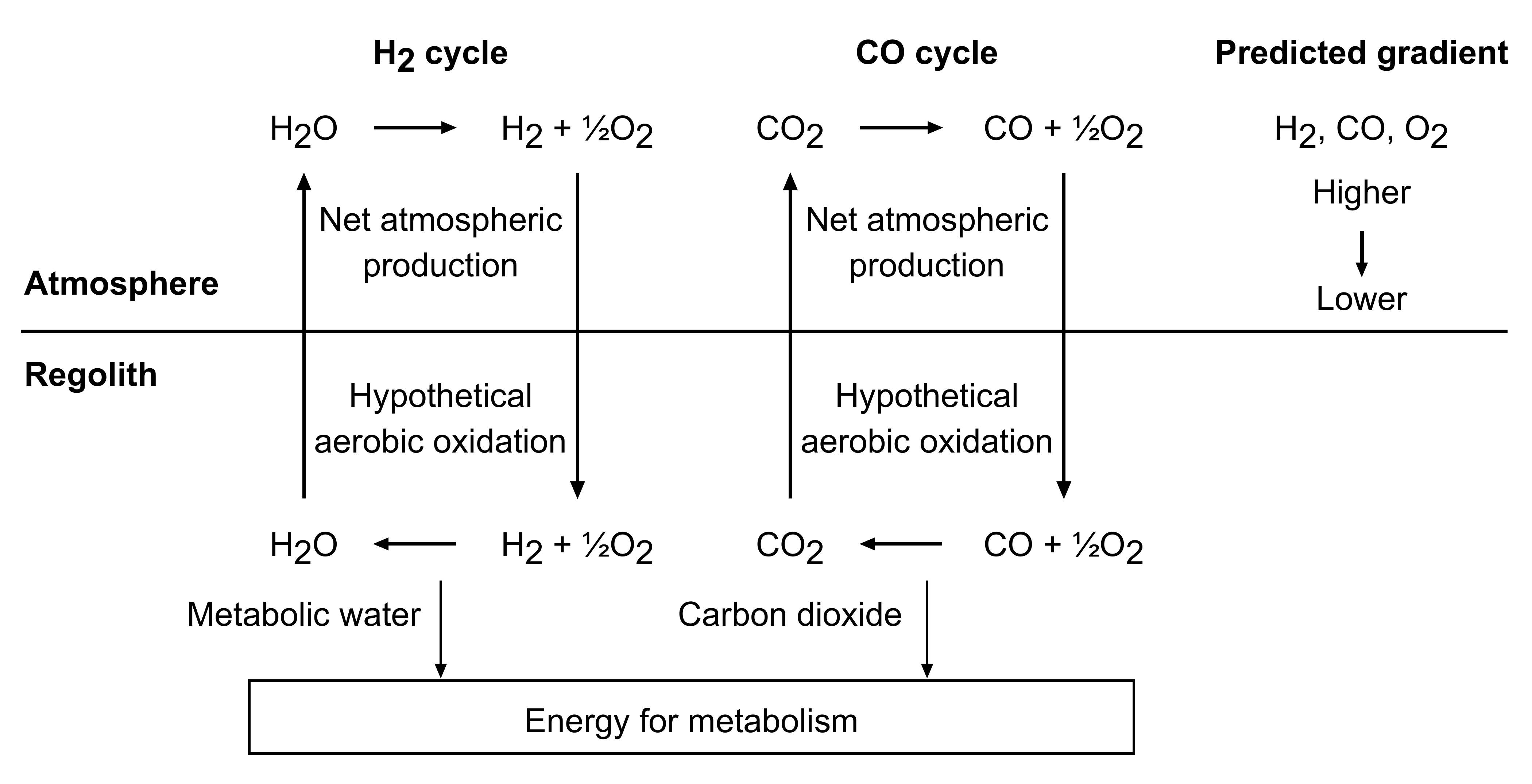}\par\vspace{6pt}
{\raggedright\sffamily\fontsize{7.5}{9.5}\selectfont \textbf{Figure 1. Hypothetical Martian H}\textbf{\textsubscript{2}}\textbf{ and CO cycles and the gradient hypothesis.} Ultraviolet-driven atmospheric photochemistry supplies H\textsubscript{2}, CO and oxidants from water and CO\textsubscript{2}. Hypothetical aerobic microbes below the surface obtain energy from H\textsubscript{2} oxidation and produce water (H\textsubscript{2} + \textonehalf{}O\textsubscript{2} \ensuremath{\rightarrow} H\textsubscript{2}O). The horizontal line marks the soil surface. Aerobic CO oxidation follows the same coupling between photochemistry and microbial energy recovery, but its net reaction produces CO\textsubscript{2} without metabolic water (CO + \textonehalf{}O\textsubscript{2} \ensuremath{\rightarrow} CO\textsubscript{2}). If soil life is a sink, H\textsubscript{2}, CO and O\textsubscript{2} produced in the atmosphere should decrease toward the ground, as H\textsubscript{2} does above soils on Earth, where soil microorganisms consume it. Photochemistry is represented by balanced net reactions of multistep processes; relative gas depletions are not shown.\par}
\end{minipage}}
\end{figure*}
\pdfbookmark[1]{2 Trace-gas metabolism in terrestrial soils}{bm3}
\section*{2 Trace-gas metabolism in terrestrial soils}
Soil microorganisms are important controllers of atmospheric H\textsubscript{2} and CO (\hyperlink{ref.conrad.1996.1}{Conrad, 1996}). Globally, they remove an estimated (5.0 \textpm{} 1.8) \texttimes{} 10\textsuperscript{10} kg H\textsubscript{2} per Earth year, about 73\% of all atmospheric H\textsubscript{2} removal during 2010–2020 (\hyperlink{ref.ouyang.2025.3}{Ouyang et~al., 2025}), and are a major CO sink (\hyperlink{ref.liu.2018.3}{Liu et~al., 2018}). Atmospheric trace gases can also be an ecosystem's main energy supply. Evidence from two Antarctic desert soils indicates that H\textsubscript{2} and CO are the microbial communities' primary energy sources; dominant organisms expressed high-affinity hydrogenases, carbon monoxide dehydrogenases and a RuBisCO lineage associated with chemosynthetic carbon fixation, and added H\textsubscript{2} stimulated CO\textsubscript{2} fixation (\hyperlink{ref.ji.2017.3}{Ji et~al., 2017}).

Atmospheric H\textsubscript{2} oxidation has since been measured across cold deserts in Antarctica, the high Arctic and the Tibetan Plateau; H\textsubscript{2}-dependent CO\textsubscript{2} fixation was significant at Antarctic and high-Arctic sites (\hyperlink{ref.ray.2022.3}{Ray et~al., 2022}). Antarctic microorganisms consume H\textsubscript{2} at \textminus{}20~\textdegree{}C, the lowest temperature tested (\hyperlink{ref.ortiz.2021.3}{Ortiz et~al., 2021}; \hyperlink{ref.hutchinson.2026.3}{Hutchinson et~al., 2026}). Autoclaved controls showed no measurable H\textsubscript{2} uptake, supporting a biological origin in the soils tested (\hyperlink{ref.ji.2017.3}{Ji et~al., 2017}; \hyperlink{ref.reji.2026.3}{Reji et~al., 2026}). Soils collected around Polloquere hot spring in Salar de Surire at 4,200~m also consumed atmospheric H\textsubscript{2} and CO in laboratory microcosms (\hyperlink{ref.garvin.2024.3}{Garvin et~al., 2024}).

On Earth this uptake leaves measurable atmospheric gradients. H\textsubscript{2} decreases near the ground on calm nights, when inversions restrict replenishment, and increases with height above a forest soil (\hyperlink{ref.hammer.2009.2}{Hammer and Levin, 2009}; \hyperlink{ref.meredith.2014.3}{Meredith et~al., 2014}). Over regions with large surface losses, H\textsubscript{2} gradients reach about 10\% across the troposphere. During 1991–1996 the land-rich Northern Hemisphere held about 3\% less H\textsubscript{2} than the Southern despite having most sources (\hyperlink{ref.novelli.1999.3}{Novelli et~al., 1999}; \hyperlink{ref.ehhalt.2009.2}{Ehhalt and Rohrer, 2009}). Nighttime CO uptake has also been attributed to soil microorganisms (\hyperlink{ref.pihlatie.2016.3}{Pihlatie et~al., 2016}). Life adapted to Martian regolith could leave analogous near-surface gradients (Figure 1).

\pdfbookmark[1]{3 Chemical energy delivery}{bm4}
\section*{3 Chemical energy delivery}
The gases this metabolism needs are present on Mars. The lower atmosphere is inferred to contain 15 \textpm{} 5~ppmv H\textsubscript{2} (\hyperlink{ref.krasnopolsky.2001.2}{Krasnopolsky and Feldman, 2001}), and Curiosity measured pressure-normalized mean abundances of 580 \textpm{} 80~ppmv CO and 1,610 \textpm{} 90~ppmv O\textsubscript{2} in Gale crater, where the uncertainties are twice the standard error of the mean and the CO sampling favors northern winter (\hyperlink{ref.trainer.2019.3}{Trainer et~al., 2019}). At 10~mbar these correspond to about 0.015~Pa H\textsubscript{2}, 0.58~Pa CO and 1.6~Pa O\textsubscript{2}. The CO partial pressure on Mars is roughly 300 times the level to which microorganisms in Antarctic soils draw CO down (\hyperlink{ref.ji.2017.3}{Ji et~al., 2017}).

H\textsubscript{2} is the most limiting of the three. Its partial pressure (0.015~Pa) is about a quarter of that in Earth's air at sea level and comparable to the estimated atmospheric H\textsubscript{2} partial pressure of about 0.026~Pa at 6,034~m on Llullaillaco (assuming a standard-atmosphere pressure of 47.0~kPa), where metagenomes encode high-affinity H\textsubscript{2} oxidation enzymes; the work did not measure H\textsubscript{2} oxidation by this community (\hyperlink{ref.lynch.2014.3}{Lynch et~al., 2014}). Nevertheless, the Martian H\textsubscript{2} concentration lies above the levels to which whole cells of a soil actinobacterium and a purified high-affinity hydrogenase draw it down (\hyperlink{ref.greening.2014.3}{Greening et~al., 2014}; \hyperlink{ref.grinter.2023.3}{Grinter et~al., 2023}), although slightly below the level reached by one Antarctic soil at 10~\textdegree{}C (\hyperlink{ref.ji.2017.3}{Ji et~al., 2017}). These are biological thresholds, which depend on enzyme affinity and cellular energy demand and could evolve lower where H\textsubscript{2} is scarce. Above them, the delivery rate sets the upper limit on how much gas can be used, as in deep-sea sediments, where the energy flux controls the size of the aerobic community (\hyperlink{ref.ry.2012.3}{Røy et~al., 2012}).

In the molecular-diffusion regime, faster diffusion at low pressure offsets the lower gas density, so delivery depends mainly on the mixing ratio of each gas; small pores restrict this advantage. For matched Earth and Mars soils at \textminus{}20~\textdegree{}C, with a 10~\textmu{}m pore radius and an absorbing horizon 5~cm deep, the Martian atmosphere supplies about 17 times as much H\textsubscript{2} and 200 times as much combined H\textsubscript{2} and CO chemical power (Table 1). The Earth case uses Antarctic gas abundances in the same idealized pore geometry. CO provides about 92\% of the Martian total, and O\textsubscript{2} delivery exceeds the stoichiometric demand about fivefold.

\begin{table*}[tbp]
{\raggedright\sffamily\fontsize{7.5}{9.5}\selectfont \textbf{Table 1. Illustrative gas delivery and chemical power at a 5~cm absorbing horizon}. Matched soils at 253.15~K with a pore radius of 10~\textmu{}m, at 101,325~Pa on Earth and 1,000~Pa on Mars. Chemical power is a local supply ceiling.\par}\vspace{5pt}
\centering{\fontsize{8.5}{10.5}\selectfont\setlength{\tabcolsep}{5pt}\renewcommand{\arraystretch}{1.15}
\begin{tabular}{@{}>{\raggedright\arraybackslash}m{190.0pt}>{\centering\arraybackslash}m{88.0pt}>{\centering\arraybackslash}m{88.0pt}>{\centering\arraybackslash}m{88.0pt}@{}}
\rowcolor{headgray} & {\sffamily\color{white}Earth reference} & {\sffamily\color{white}Mars reference} & {\sffamily\color{white}Mars to Earth ratio} \\
H\textsubscript{2} flux\newline (nmol m\textsuperscript{-2} s\textsuperscript{-1}) & 2.87 & 47.8 & 16.7 \\\arrayrulecolor{rulegray}\hline
CO flux\newline (nmol m\textsuperscript{-2} s\textsuperscript{-1}) & 0.0704 & 476 & 6,770 \\\arrayrulecolor{rulegray}\hline
H\textsubscript{2} chemical power\newline (mW m\textsuperscript{-2}) & 0.609 & 9.55 & 15.7 \\\arrayrulecolor{rulegray}\hline
CO chemical power\newline (mW m\textsuperscript{-2}) & 0.0169 & 111 & 6,580 \\\arrayrulecolor{rulegray}\hline
Combined chemical power\newline (mW m\textsuperscript{-2}) & 0.626 & 121 & 193 \\
\arrayrulecolor{black}\specialrule{0.6pt}{0pt}{0pt}
\end{tabular}}
\end{table*}
The combined chemical power ratio depends strongly on pore size (Figure 2), rising from about 10 at a pore radius of 0.1~\textmu{}m to about 260 at 100~\textmu{}m. Below a pore radius of about 0.15~\textmu{}m, H\textsubscript{2} delivery is lower on Mars than on Earth. The \textpm{}5~ppmv uncertainty in Martian H\textsubscript{2} puts the H\textsubscript{2} ratio at 10~\textmu{}m between 11 and 22, and the higher CO abundances retrieved from orbit would raise the combined ratio to about 260–310. Pore connectivity, ice, salts or diffusion barriers could change the comparison substantially.

\begin{figure*}[tbp]
\centering\fcolorbox{framegray}{white}{\begin{minipage}{\dimexpr\textwidth-2\fboxsep-2\fboxrule\relax}
\centering\includegraphics[width=460.8pt]{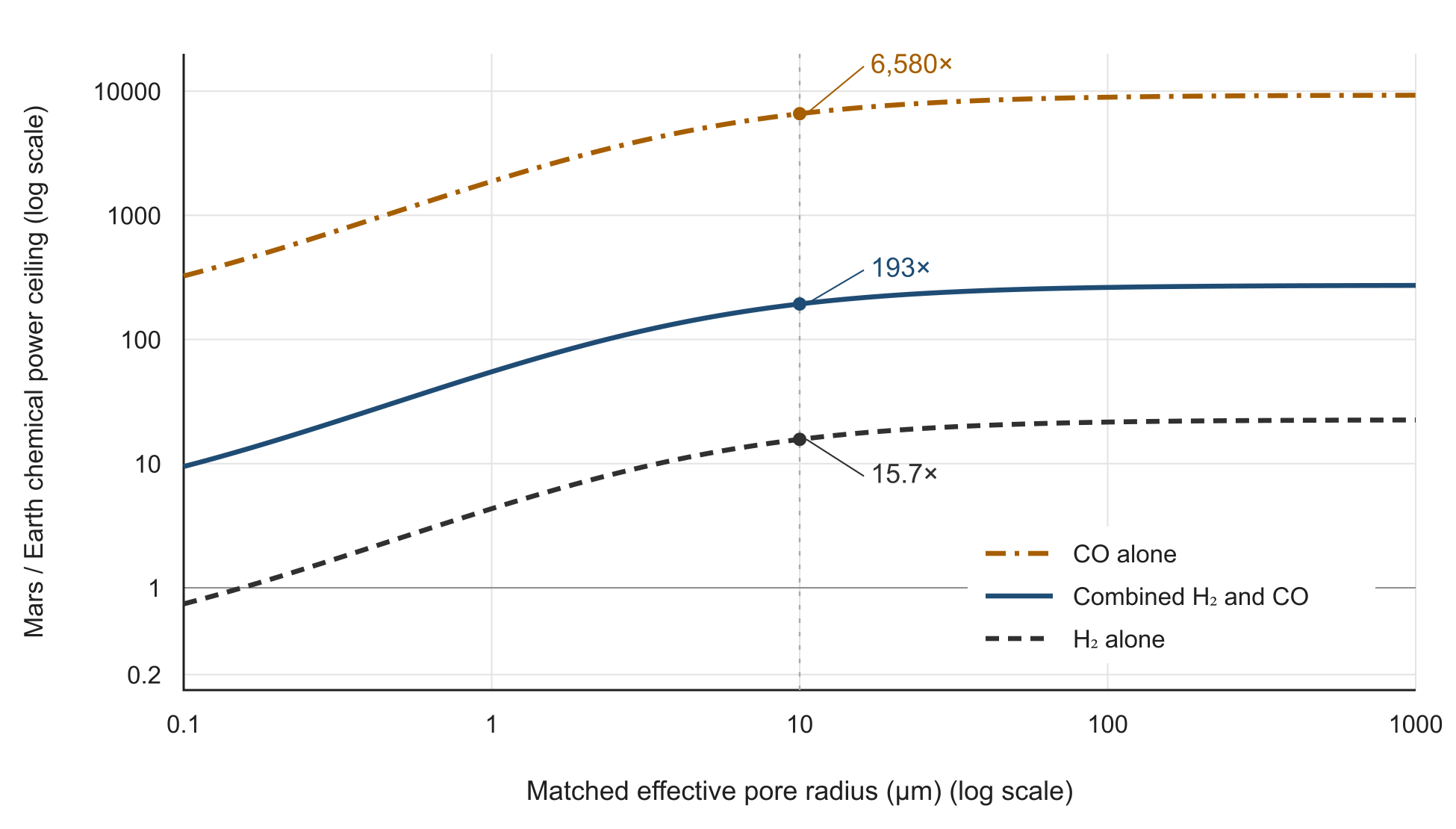}\par\vspace{6pt}
{\raggedright\sffamily\fontsize{7.5}{9.5}\selectfont \textbf{Figure 2}. \textbf{The ratio of chemical power on Mars to that on Earth varies with pore radius}. Combined H\textsubscript{2} and CO oxidation, H\textsubscript{2} oxidation alone and CO oxidation alone are shown for matched gas-filled pores at 253.15~K. At a pore radius of 10~\textmu{}m the respective ratios are 193, 15.7 and about 6,580. Both axes are logarithmic; the unity line marks equal supply ceilings. Chemical power is a local supply ceiling.\par}
\end{minipage}}
\end{figure*}
These are generous local supply ceilings. Transport losses, uptake thresholds, physiology and conversion losses reduce the usable power, and over large areas sustained consumption is limited by photochemical replenishment of the atmosphere (\hyperlink{ref.weiss.2000.3}{Weiss et~al., 2000}; \hyperlink{ref.sholes.2019.3}{Sholes et~al., 2019}). The largest H\textsubscript{2} and CO consumption that \hyperlink{ref.sholes.2019.3}{Sholes et~al.} (\hyperlink{ref.sholes.2019.3}{2019}) found compatible with their assumed atmosphere corresponds to about 0.6~\textmu{}W m\textsuperscript{\textminus{}2} each, four to five orders of magnitude below the local ceilings, so local ceilings cannot be multiplied by planetary area. More energy also need not mean more biomass: bioavailable nitrogen, phosphorus, sulfur and trace elements, cellular hydration and the duration of warmth may limit growth more tightly, and extra energy could support maintenance and repair instead (\hyperlink{ref.ray.2022.3}{Ray et~al., 2022}; \hyperlink{ref.ehlmann.2026.2}{Ehlmann and Wordsworth, 2026}).

Local nutrient acquisition could reduce the need for transport through a continuous soil-water network: bacteria acquired iron when in direct contact with nontronite clay under hydrated laboratory conditions (\hyperlink{ref.parrello.2016.3}{Parrello et~al., 2016}). Such local acquisition could complement atmospheric trace-gas metabolism in otherwise dry regolith, provided that a sufficiently solvated cell–mineral interface is maintained. Bacterial acidification in a thin water film at a mineral–bacteria–air interface was demonstrated (\hyperlink{ref.oulkadi.2014.3}{Oulkadi et~al., 2014}), providing a precedent for localized weathering chemistry. Whether this process can supply adequate nutrients under Martian conditions remains untested.

For energy substrates, gas-phase delivery matters because liquid-water pathways for substrate transport at the present Martian surface are local and transient (Sections 5.2 and 5.7). Desert-soil microorganisms already consume atmospheric H\textsubscript{2} when aqueous transport is restricted, although hydration strongly stimulates uptake (\hyperlink{ref.jordaan.2020.3}{Jordaan et~al., 2020}). Besides energy, H\textsubscript{2} oxidation yields one water molecule per H\textsubscript{2}, so a mixed metabolism could draw most of its energy from CO and part of its water from H\textsubscript{2} (Section 5.6).

The O\textsubscript{2} available is sufficient for aerobic respiration. At the reference O\textsubscript{2} partial pressure, a pure-water equilibrium extrapolation gives roughly 20–50~nM dissolved O\textsubscript{2} between +25 and \textminus{}20~\textdegree{}C (\hyperlink{ref.sander.2023.1}{Sander, 2023}), above the 3~nM or less at which a bacterium has grown aerobically (\hyperlink{ref.stolper.2010.3}{Stolper et~al., 2010}); modeled near-surface brines can hold enough O\textsubscript{2} for aerobic microorganisms (\hyperlink{ref.stamenkovic.2018.3}{Stamenković et~al., 2018}). The cytochrome \textit{bd} oxidase of \textit{Escherichia coli} has a half-saturation constant of 3–8~nM O\textsubscript{2} (\hyperlink{ref.dmello.1996.3}{D'Mello et~al., 1996}), and some soil Acidobacteria respire down to 1~nM O\textsubscript{2} (\hyperlink{ref.trojan.2021.3}{Trojan et~al., 2021}). Where O\textsubscript{2} is scarce, perchlorate, which is probably widespread in Martian soil (\hyperlink{ref.hecht.2009.3}{Hecht et~al., 2009}; \hyperlink{ref.clark.2016.2}{Clark and Kounaves, 2016}), could replace it: bacteria reduce perchlorate with H\textsubscript{2} (\hyperlink{ref.giblin.2000.3}{Giblin et~al., 2000}; \hyperlink{ref.thrash.2010.3}{Thrash et~al., 2010}), releasing about as much energy per mole of H\textsubscript{2} as aerobic oxidation.

Other reactions that consume H\textsubscript{2} are poorly suited to the atmospheric supply. At \textminus{}20~\textdegree{}C, with 1~mM acetate at pH 7, reducing CO\textsubscript{2} to acetate with atmospheric H\textsubscript{2} would be endergonic, and reported H\textsubscript{2}-uptake thresholds for tested methanogens are 10–70~nM (\hyperlink{ref.conrad.1996.1}{Conrad, 1996}), far above the roughly 0.16~nM of a \textminus{}20~\textdegree{}C pure-water equilibrium estimate for Martian air. Respiration with O\textsubscript{2} or perchlorate releases about 200–240~kJ per mol H\textsubscript{2}, and on Earth atmospheric H\textsubscript{2} is consumed by high-affinity hydrogenases coupled to aerobic respiration (\hyperlink{ref.greening.2015.3}{Greening et~al., 2015}). Anaerobic CO oxidation, which releases H\textsubscript{2}, remains exergonic (\hyperlink{ref.diender.2015.3}{Diender et~al., 2015}), so oxygen-poor microsites could be sources of H\textsubscript{2}. The hypothesis therefore concerns aerated, gas-connected regolith.

\pdfbookmark[1]{4 Atmospheric evidence and the inferred hydrogen sink on Mars}{bm5}
\section*{4 Atmospheric evidence and the inferred hydrogen sink on Mars}
The idea that Martian organisms could live on atmospheric energy is not new. The diffusive delivery of H\textsubscript{2} and CO into the regolith has been calculated, and photochemical models have been used to estimate how much biological uptake the atmosphere could accommodate (\hyperlink{ref.weiss.2000.3}{Weiss et~al., 2000}; \hyperlink{ref.sholes.2019.3}{Sholes et~al., 2019}). The previously assumed budgets limited an atmosphere-fed biosphere to a small size. The coexistence of H\textsubscript{2} and CO with O\textsubscript{2} has even been proposed as an ``antibiosignature'' (\hyperlink{ref.sholes.2019.3}{Sholes et~al., 2019}), but these gases also coexist in Earth's atmosphere. All estimates of biological uptake are only as secure as the budgets of the atmospheric models they rely on. A recent model that accumulates H\textsubscript{2} reopens the possibility of a much larger biosphere, if its surplus is real.

Neither the surplus nor the lower-atmosphere H\textsubscript{2} abundance is established by a direct measurement. The widely used 15 \textpm{} 5~ppmv value was inferred from upper-atmosphere observations with a model of transport and chemistry, and no global trend in lower-atmosphere H\textsubscript{2} has been measured (\hyperlink{ref.krasnopolsky.2001.2}{Krasnopolsky and Feldman, 2001}). Photochemical models of the time predicted about 40~ppmv H\textsubscript{2}, 2.7 times the inferred abundance (\hyperlink{ref.krasnopolsky.2001.2}{Krasnopolsky and Feldman, 2001}). Model B of \hyperlink{ref.zahnle.2008.3}{Zahnle et~al.} (\hyperlink{ref.zahnle.2008.3}{2008}) gives 19~ppmv with diffusion-limited hydrogen escape, oxidant deposition and a drier stratosphere, but 40–50~ppmv with the lower escape flux derived from Mariner observations, and uncertain parameters have been fitted both without and with biological uptake (\hyperlink{ref.sholes.2019.3}{Sholes et~al., 2019}). The models may overproduce H\textsubscript{2}, or the atmosphere may contain an unrecognized sink; which of the two holds is not known. A model discrepancy is therefore a reason to test the budget.

In the three-dimensional simulations of \hyperlink{ref.luo.2026.3}{Luo et~al.} (\hyperlink{ref.luo.2026.3}{2026}), H\textsubscript{2} rose steadily over ten Martian years after CO was brought close to equilibrium. The standard increase was 0.49~ppmv per Martian year, with 0.40–0.74~ppmv per Martian year across the model cases. If the real atmosphere is approximately steady and the other modeled terms are correct, the standard drift requires an additional sink of about 3.02 \texttimes{} 10\textsuperscript{8} kg H\textsubscript{2} per Earth year; the cases span (2.5–4.6) \texttimes{} 10\textsuperscript{8} kg H\textsubscript{2} per Earth year, a sensitivity range. This is about 0.6\% of Earth's microbial soil sink. Its effective global-mean deposition velocity is about 5 \texttimes{} 10\textsuperscript{\textminus{}4} cm s\textsuperscript{\textminus{}1} at the Section 3 reference conditions, roughly a hundred times below terrestrial field means (\hyperlink{ref.smithdowney.2008.3}{Smith-Downey et~al., 2008}; \hyperlink{ref.schmitt.2009.3}{Schmitt et~al., 2009}).

Global CO gives a different result: Luo et~al.'s model contains less CO than orbital retrievals, so an additional global CO sink would worsen that comparison. A widespread dual-gas metabolism must therefore explain its H\textsubscript{2}-to-CO uptake ratio within a coupled atmospheric budget. The lower CO measured at Gale crater is a separate question about local removal (Section 7).

The H\textsubscript{2} residual is about 41 times the selected MAVEN-derived mean thermal atomic-H escape of 7.4 \texttimes{} 10\textsuperscript{6} kg H per Earth year (\hyperlink{ref.mayyasi.2023.3}{Mayyasi et~al., 2023}). This is a scale comparison: resolving a net model surplus requires the change in loss relative to the model's own boundary conditions. Temperature, seasonal sampling and nonthermal loss affect the comparison, and newer EMUS retrievals yield higher seasonal rates (\hyperlink{ref.brines.2026b.3}{Brines et~al., 2026b}). Luo et~al. do not report an integrated escape term that permits that correction here. A consistent annual escape budget remains necessary.

Aerobic oxidation of the H\textsubscript{2} residual alone would consume about 2.4 \texttimes{} 10\textsuperscript{9} kg O\textsubscript{2} per Earth year, about 0.008\% of the atmospheric O\textsubscript{2} inventory per Earth year. Over ten Martian years, the demand would be about 0.15\% of that inventory, compared with Luo et~al.'s modeled increase of 0.09\% over the same interval. This approximate comparison treats 1,610~ppmv as a representative O\textsubscript{2} abundance. Both changes are small relative to the inventory. H\textsubscript{2} oxidation returns water and opposes the photochemical production of H\textsubscript{2} and O\textsubscript{2} (Figure 1), but a coupled calculation is needed to determine the net oxygen response. Aerobic CO oxidation would add oxygen demand, whose global magnitude is unknown.

The residual neither locates the sink nor identifies its origin. Luo et~al. discuss known model limitations, including underestimated ozone and uncertain reaction rates. One rate adjustment reduced H\textsubscript{2} growth by about 18\%, and such corrections could reduce or remove the surplus. An exploratory comparison of digitized, non-coincident terminator profiles suggests 1.6–3.2 times more water vapor at 30–70~km than in the model (\hyperlink{ref.fedorova.2023.3}{Fedorova et~al., 2023}; \hyperlink{ref.brines.2026a.3}{Brines et~al., 2026a}); sampling differences may contribute, but if this reflects a model dry bias, the required sink could be larger, although the net effect must be recalculated within the coupled model. Independent budgets and near-surface observations are needed to establish an unexplained sink; Gungnir's direct experiment need not wait for one (Sections 9 and 10).

Figure 3 compares the conditional removal requirement with Earth's H\textsubscript{2} sinks and independent estimates of Martian chemical loss and escape. For illustration, combining this residual with chemical H\textsubscript{2} loss from a separate model gives a cross-model residual fraction of about 87\%, or 81\% with diffusion-limited molecular H\textsubscript{2} escape added, compared with about 73\% microbial removal on Earth. Atomic-H escape can follow chemical H\textsubscript{2} destruction or originate directly from water, so the Mars bars must not be summed.

\begin{figure*}[tbp]
\centering\fcolorbox{framegray}{white}{\begin{minipage}{\dimexpr\textwidth-2\fboxsep-2\fboxrule\relax}
\centering\includegraphics[width=460.8pt]{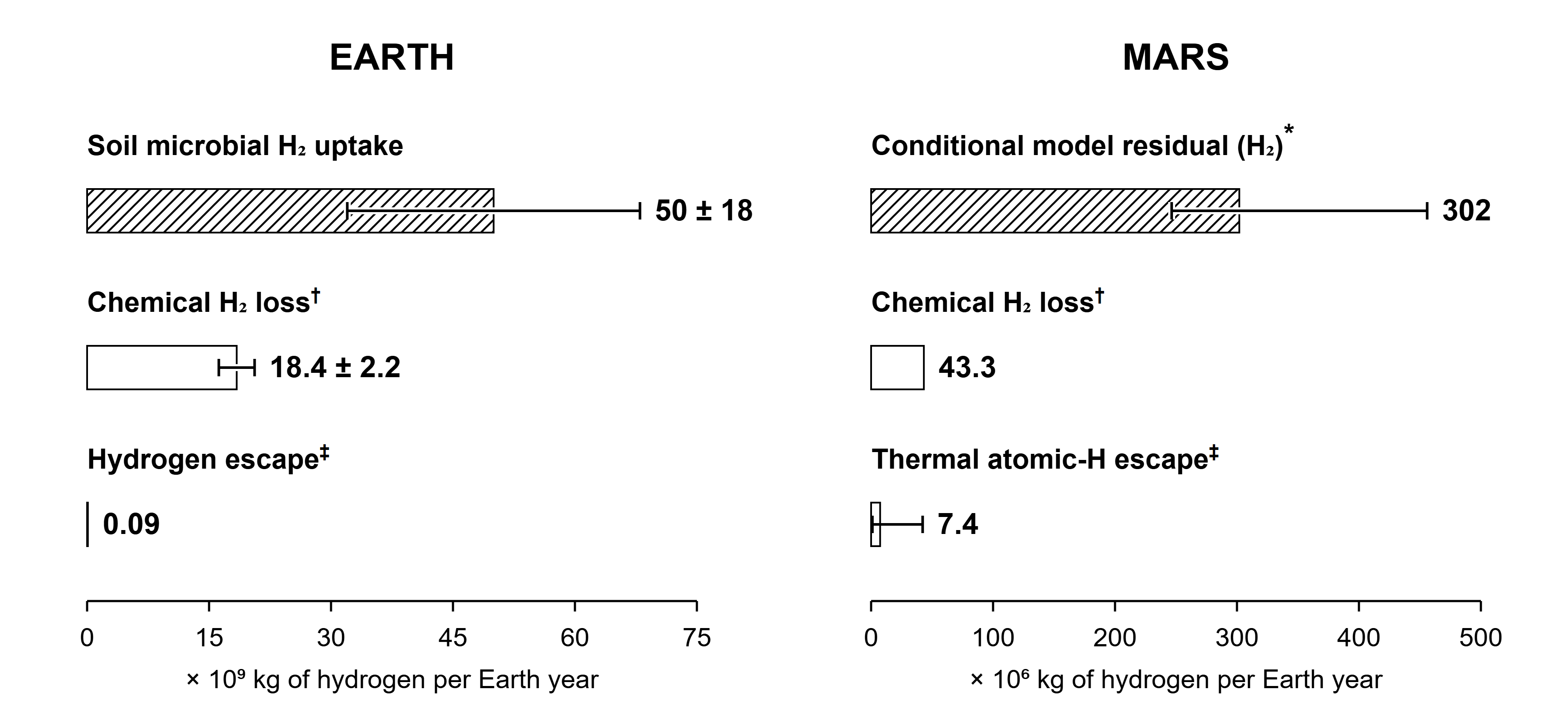}\par\vspace{6pt}
{\raggedright\sffamily\fontsize{7.5}{9.5}\selectfont \textbf{Figure 3. }Hydrogen removal rates and the modeled Martian residual. Bars compare absolute hydrogen mass rates per Earth year on separate linear scales (Earth values \texttimes{} 10\textsuperscript{9} kg and Mars values \texttimes{} 10\textsuperscript{6} kg of hydrogen). *Conditional model residual of 3.02 \texttimes{} 10\textsuperscript{8} kg H\textsubscript{2}, required if atmospheric H\textsubscript{2} is steady and the other rates modeled by \hyperlink{ref.luo.2026.3}{Luo et~al.} (\hyperlink{ref.luo.2026.3}{2026}) are correct; the interval spans model cases, and the mechanism is unknown. \textbf{\textsuperscript{\textdagger{}}}Chemical and biological removal. Earth: microbial soil uptake, (5.0 \textpm{} 1.8) \texttimes{} 10\textsuperscript{10} kg H\textsubscript{2}, and atmospheric OH oxidation, (1.84 \textpm{} 0.22) \texttimes{} 10\textsuperscript{10} kg H\textsubscript{2} (\hyperlink{ref.ouyang.2025.3}{Ouyang et~al., 2025}); intervals indicate \textpm{}1 standard deviation. Mars: chemical loss by reaction with OH and O(\textsuperscript{1}D), 4.33 \texttimes{} 10\textsuperscript{7} kg H\textsubscript{2}, from a separate photochemical model (\hyperlink{ref.krasnopolsky.2019.1}{Krasnopolsky, 2019}). \textbf{\textsuperscript{\textdaggerdbl{}}}Escape to space. Earth: about 9 \texttimes{} 10\textsuperscript{7} kg of hydrogen (\hyperlink{ref.catling.2009.2}{Catling and Zahnle, 2009}). Mars: mean thermal atomic-H escape derived from MAVEN, 7.4 \texttimes{} 10\textsuperscript{6} kg H (\hyperlink{ref.mayyasi.2023.3}{Mayyasi et~al., 2023}); the interval spans rates near aphelion and perihelion (\hyperlink{ref.clarke.2024.3}{Clarke et~al., 2024}). Nonthermal escape and the higher EMUS estimates (\hyperlink{ref.brines.2026b.3}{Brines et~al., 2026b}) are not shown. The Mars bars must not be summed: atomic-H escape can follow chemical H\textsubscript{2} destruction or come directly from water.\par}
\end{minipage}}
\end{figure*}
If the inferred sink is real and biological, the Martian biosphere may be large. The inferred H\textsubscript{2} removal is about ten times the largest uptake allowed by \hyperlink{ref.sholes.2019.3}{Sholes et~al.} (\hyperlink{ref.sholes.2019.3}{2019}), approximately 2.9 \texttimes{} 10\textsuperscript{7} kg H\textsubscript{2} per Earth year, and about a hundred times the earlier ceiling of roughly 3 \texttimes{} 10\textsuperscript{6} kg H\textsubscript{2} per Earth year in \hyperlink{ref.weiss.2000.3}{Weiss et~al.} (\hyperlink{ref.weiss.2000.3}{2000}). These ceilings depend on different photochemical budgets and boundary conditions; they cannot be combined into a single range. The Luo-derived residual would supply about 1~GW of chemical power from H\textsubscript{2} oxidation alone. At the cell-specific rates inferred from Antarctic-soil assays, it would support about 10\textsuperscript{23}–10\textsuperscript{25} cells operating at those rates (\hyperlink{ref.ortiz.2021.3}{Ortiz et~al., 2021}). An optimistic maintenance scenario, using the 3 \texttimes{} 10\textsuperscript{\textminus{}20} W per cell adopted by Sholes et~al. from sulfate reducers in hydrated anoxic sediments and complete use of the chemical power, gives about 3 \texttimes{} 10\textsuperscript{28} cells, or 2 \texttimes{} 10\textsuperscript{12} kg of biomass. That benchmark is not validated for dry, irradiated aerobic surface cells; the two estimates describe different physiological states.

The possible biosphere is therefore much smaller than Earth's by hydrogen uptake, but large in absolute terms. Attributing the whole residual to life requires one calculation consistent with CO, O\textsubscript{2}, other species and the planetary redox budget. A smaller biological contribution remains possible. The concentration of activity in an accessible, briefly warm surface layer is a further hypothesis, examined next.

\pdfbookmark[1]{5 Dryness, cold and evolutionary adaptations}{bm6}
\section*{5 Dryness, cold and evolutionary adaptations}
Water scarcity, cold, low pressure, radiation and salts make Mars a difficult environment for life as we know it. The supply of trace gases is more favorable on Mars than on Earth, but using that energy requires adaptations to these stresses. Cold slows chemical reactions and molecular transport, even if a solvent keeps the cytoplasm liquid; evolution can improve performance in the cold but cannot remove that dependence, although very slow metabolism may persist at \textminus{}40~\textdegree{}C (\hyperlink{ref.price.2004.2}{Price and Sowers, 2004}). The water-activity limits of terrestrial cells reflect their biochemistry and need not apply unchanged to Martian life. Dry-working enzymes and alternative cytoplasmic compositions offer ways around those limits, although complete metabolism under warm (above \textminus{}20~\textdegree{}C), dry Martian conditions has not been demonstrated.

\pdfbookmark[2]{5.1 What a biological sink would require}{bm7}
\subsection*{5.1 What a biological sink would require}
The warmest conditions occur in a thin, transiently heated skin. At InSight, the mean temperature at 10–20~cm depth is about \textminus{}56~\textdegree{}C, with a diurnal thermal skin depth of 3.3~cm (\hyperlink{ref.spohn.2024.3}{Spohn et~al., 2024}). In a general circulation model, the accumulated hours above 0~\textdegree{}C in the Hellas basin are comparable to those in the Antarctic dry valleys (\hyperlink{ref.haberle.2001.3}{Haberle et~al., 2001}), but that warmth fades within centimeters. A shallow covering of dust screens ultraviolet light, while cosmic rays penetrate much deeper (\hyperlink{ref.munozcaro.2006.3}{Muñoz Caro et~al., 2006}; \hyperlink{ref.hassler.2014.3}{Hassler et~al., 2014}). Energy from H\textsubscript{2} and CO could pay for the repair of radiation damage during active intervals. For atmosphere-fed life, the most favorable depth would therefore be shallow but not exposed: deep enough to escape ultraviolet light and the strongest drying, but shallow enough to share the diurnal warming and exchange gases rapidly with the atmosphere.

The Antarctic H\textsubscript{2} experiments establish activity at \textminus{}20~\textdegree{}C; neither \hyperlink{ref.ortiz.2021.3}{Ortiz et~al.} (\hyperlink{ref.ortiz.2021.3}{2021}) nor \hyperlink{ref.hutchinson.2026.3}{Hutchinson et~al.} (\hyperlink{ref.hutchinson.2026.3}{2026}) tested those soils at colder temperatures. Other microbial activities extend lower. \textit{Planococcus halocryophilus} mineralized labeled acetate at \textminus{}25~\textdegree{}C (\hyperlink{ref.mykytczuk.2013.3}{Mykytczuk et~al., 2013}), and year-long leucine-incorporation experiments detected activity in \textit{Colwellia} and \textit{Psychrobacter} at \textminus{}36~\textdegree{}C without demonstrating sustained population growth (\hyperlink{ref.ewert.2025.3}{Ewert et~al., 2025}).

The cell-specific H\textsubscript{2}-derived power in the Antarctic assays was about 37 times lower at \textminus{}20 than at +10~\textdegree{}C (\hyperlink{ref.ortiz.2021.3}{Ortiz et~al., 2021}). Illustrative extrapolations from the Antarctic H\textsubscript{2} response give rates at \textminus{}30 and \textminus{}40~\textdegree{}C of about 25\% and 5\% of the \textminus{}20~\textdegree{}C rate; a broader microbial-community response gives about 12\% and 1\% (\hyperlink{ref.ortiz.2021.3}{Ortiz et~al., 2021}; \hyperlink{ref.price.2004.2}{Price and Sowers, 2004}). Freezing, hydration and solvent viscosity further affect the response. Long colder intervals could nevertheless contribute appreciably to annual uptake, reducing the demand during brief warm intervals.

Assuming an appropriate solvent and sufficient water retention, consider uptake over 90\% of Mars's surface during warm intervals totaling one tenth of an Earth year. Maximum surface-temperature mapping motivates this illustrative area (\hyperlink{ref.piqueux.2024.3}{Piqueux et~al., 2024}). Consuming the entire inferred H\textsubscript{2} residual would require about 0.37~nmol H\textsubscript{2} m\textsuperscript{\textminus{}2} s\textsuperscript{\textminus{}1} while active, about 7\% of the terrestrial land mean. Reducing either occupied area or active duration tenfold raises the required rate tenfold; reducing both raises it a hundredfold. The overlap of temperature and hydration at cell depth must constrain both quantities.

At \textminus{}20~\textdegree{}C and the lower Martian H\textsubscript{2} partial pressure, this would require about ten times the H\textsubscript{2}-oxidizing capacity per square meter of average terrestrial soil operating near 10~\textdegree{}C. These estimates assume enzyme-limited uptake. In humid terrestrial soils, diffusion often limits consumption, whereas microbial activity matters more in very dry or cold soils (\hyperlink{ref.yonemura.1999.3}{Yonemura et~al., 1999}; \hyperlink{ref.smithdowney.2008.3}{Smith-Downey et~al., 2008}; \hyperlink{ref.schmitt.2009.3}{Schmitt et~al., 2009}; \hyperlink{ref.bertagni.2021.3}{Bertagni et~al., 2021}). Where terrestrial uptake is diffusion-limited, the roughly 17-fold higher local H\textsubscript{2} delivery could help support the 10-fold higher H\textsubscript{2}-oxidizing capacity of the modeled Mars microbes (Section 3).

Faster delivery could therefore let the same enzymatic capacity consume more H\textsubscript{2} on Mars than in a diffusion-limited terrestrial soil. The required warm-window flux lies far below the local delivery ceiling, and its deposition velocity of about 0.005~cm s\textsuperscript{\textminus{}1} falls within the terrestrial range (\hyperlink{ref.rhee.2006.3}{Rhee et~al., 2006}). Under the enzyme-limited comparison, a biological sink only 0.6\% the size of Earth's would require an H\textsubscript{2}-oxidizing capacity in the warm skin comparable to or greater than that of the microorganisms in Earth's soils per square meter, operating briefly and in the cold.

\pdfbookmark[2]{5.2 Dryness as the main obstacle}{bm8}
\subsection*{5.2 Dryness as the main obstacle}
Dryness is the greatest obstacle to life as we know it. Halophilic archaea and xerophilic fungi grow at water activities near 0.64, and \textit{Aspergillus penicillioides} has formed septate germlings at 0.585 (\hyperlink{ref.stevenson.2015.3}{Stevenson et~al., 2015}, \hyperlink{ref.stevenson.2017a.3}{2017a}). These limits were measured in liquid or gel media. In a mineral substrate supplied only with water vapor, DNA accumulated and small cells were observed at a water activity of 0.34, though not at 0.12 (\hyperlink{ref.raghavendra.2026.3}{Raghavendra et~al., 2026}). That experiment used 30~\textdegree{}C and terrestrial air and measured DNA, but it suggests that limits from liquid media need not transfer directly to porous minerals. Water adsorption onto grains and hydration of salts may contribute to the observed response.

Martian warm hours are also the driest: daytime relative humidity is below about 1\% at Gale and below the sensor's 2\% accuracy limit at Jezero (\hyperlink{ref.savijarvi.2015.3}{Savijärvi et~al., 2015}, \hyperlink{ref.savijarvi.2024.3}{2024}). Heating can redistribute adsorbed water into cooler pores. Water-activity increases of 0.06–0.12 were measured in laboratory soils, and their planetary relevance was modeled (\hyperlink{ref.mellon.2025.3}{Mellon et~al., 2025}). Appreciable enhancement required rapid warming, such as emergence from a boulder's shadow; ordinary heating of a flat surface produced little enhancement. Present Martian conditions generally failed to reach the adopted benchmarks of water activity above 0.6 and temperature above \textminus{}40~\textdegree{}C, although local disequilibrium near sublimating ice could be more favorable. At high obliquity, a wetter atmosphere and greater adsorbed-water inventory could permit periodic crossings of those benchmarks. Such intervals offer a possible bridge from more familiar habitats to stronger dry adaptations, without requiring continuous activity in the driest present-day regolith. Their geographic extent was not established. Life active in the heated skin must therefore tolerate much lower water activities or use brief humid intervals.

High Andean soils, where atmospheric H\textsubscript{2} partial pressure is comparable to that on Mars, provide an example of the conditions that could select for such survival strategies. At 6,034–6,330~m on Llullaillaco, microbial communities were found in soils containing only about 0.25\% water by mass (\hyperlink{ref.lynch.2012.3}{Lynch et~al., 2012}); at 6,034~m, the dominant \textit{Pseudonocardia} genome encoded a high-affinity H\textsubscript{2}-oxidizing hydrogenase and a CO-oxidation pathway (\hyperlink{ref.lynch.2014.3}{Lynch et~al., 2014}). No complete photosynthetic pathways were detected in the metagenome; intense ultraviolet light and water limitation may favor trace-gas metabolism in sheltered soil over photosynthesis at the irradiated surface (\hyperlink{ref.lynch.2012.3}{Lynch et~al., 2012}, \hyperlink{ref.lynch.2014.3}{2014}). Lower on Llullaillaco, at 5,737~m, surface temperatures fell to \textminus{}14.5~\textdegree{}C overnight and rose rapidly in the morning; on nearby Socompa at 5,500~m, they ranged from \textminus{}10.2 to 56.2~\textdegree{}C (\hyperlink{ref.lynch.2012.3}{Lynch et~al., 2012}). Such midday heating would very likely dry the surface soil severely. Occasional snowmelt could provide water for renewed activity, as \hyperlink{ref.lynch.2014.3}{Lynch et~al.} (\hyperlink{ref.lynch.2014.3}{2014}) proposed. These conditions could favor cells able to survive daily freezing, warming and drying cycles and resume metabolism during favorable windows, resembling the strategy proposed here for Mars under more severe water limitation. 

Drying inhibits metabolism in three distinct ways: enzymes lose hydration, the cytoplasm vitrifies and macromolecules become crowded. In protein powders, the hydration long thought necessary for enzyme activity is reached only at about 70–80\% relative humidity (\hyperlink{ref.lind.2004.3}{Lind et~al., 2004}), although isolated enzymes can work with far less (Section 5.3). Cells losing water to external ice vitrified between about \textminus{}10 and \textminus{}26~\textdegree{}C, which may halt metabolism by restricting diffusion; drying can also cause vitrification (\hyperlink{ref.clarke.2013.3}{Clarke et~al., 2013}). Intracellular transition temperatures depend on composition and were lowered by glycerol in tested bacteria (\hyperlink{ref.fonseca.2016.3}{Fonseca et~al., 2016}). Crowding also changes protein and cellular function (\hyperlink{ref.monterroso.2024.3}{Monterroso et~al., 2024}). Terrestrial cells usually survive severe drying by becoming dormant. Continued activity would require adaptations addressing all three obstacles.

\pdfbookmark[2]{5.3 Enzymes at low hydration}{bm9}
\subsection*{5.3 Enzymes at low hydration}
Isolated enzymes, including a hydrogenase, work with far less water than whole cells. Freeze-dried with excess cytochrome c\textsubscript{3}, the hydrogenase of \textit{Desulfovibrio vulgaris} Miyazaki reduces the cytochrome under H\textsubscript{2}, partly reoxidizes it when H\textsubscript{2} is removed and catalyzes H\textsubscript{2}–D\textsubscript{2} exchange (\hyperlink{ref.kimura.1979.3}{Kimura et~al., 1979}; \hyperlink{ref.yagi.2013.2}{Yagi and Higuchi, 2013}). The dried enzyme alone also converts para- to ortho-hydrogen at up to about 1/340 of its rate in solution, a reaction in which water does not participate. These reactions demonstrate H\textsubscript{2} activation and electron transfer without liquid water.

Other enzymes function at water activities encountered in Martian regolith. Pig liver esterase hydrolyzed a vapor-phase substrate at a water activity of about 0.07 and 20~\textdegree{}C, at about 7\% of its more hydrated rate; no-enzyme and heat-denatured controls were inactive (\hyperlink{ref.lind.2004.3}{Lind et~al., 2004}). Thus, the hydration threshold of whole cells is not a universal threshold for enzymatic catalysis.

Enzymes also work in glycerol with almost no water. In glycerol containing 1\% water, {\upalpha}-chymotrypsin hydrolyzes phenyl acetate at about 40\% of its rate in water; at 0.05\% water or less it is more than 100 times slower (\hyperlink{ref.castro.2000.1}{Castro, 2000}). Other proteases are active in such glycerol (\hyperlink{ref.castro.2003.2}{Castro and Knubovets, 2003}). Lysozyme can refold and regain part of its activity in 99.8\% glycerol, and maintains a native-like structure in glycerol containing 1\% water (\hyperlink{ref.rariy.1997.2}{Rariy and Klibanov, 1997}; \hyperlink{ref.knubovets.1999.3}{Knubovets et~al., 1999}). Both catalysis and protein folding can therefore persist far below familiar cellular hydration limits.

\pdfbookmark[2]{5.4 Glycerol as a co-solvent}{bm10}
\subsection*{5.4 Glycerol as a co-solvent}
For these reactions to support a whole cell, its cytoplasm must remain fluid and its macromolecules uncrowded as it dries. Glycerol is an obvious candidate because microorganisms already make it in large amounts. \textit{Dunaliella parva} holds about 2.1 M glycerol, and glycerol-rich fungal spores germinate at low water activities (\hyperlink{ref.benamotz.1973.2}{Ben-Amotz and Avron, 1973}; \hyperlink{ref.stevenson.2017b.3}{Stevenson et~al., 2017b}). Glycerol mixes with water in all proportions, suppresses crystallization and is far less volatile than water. Added water lowers its glass transition, which is near \textminus{}79~\textdegree{}C for pure glycerol (\hyperlink{ref.jakobsen.2016.3}{Jakobsen et~al., 2016}). These properties address the cellular obstacles, but cellular mixtures can vitrify at substantially warmer temperatures than pure glycerol: during freezing, \textit{Lactobacillus bulgaricus} cells treated with 0.58 M glycerol had intracellular glass transitions near \textminus{}33~\textdegree{}C after growth in whey and \textminus{}45 to \textminus{}46~\textdegree{}C after growth in MRS broth (\hyperlink{ref.fonseca.2016.3}{Fonseca et~al., 2016}).

Glycerol would also limit crowding. On a conserved mass basis, a cell initially containing 60\% glycerol, 20\% water and 20\% protein would increase its protein mass fraction only from 20\% to 25\% on losing all its water. At moderate concentrations, glycerol stabilizes native protein structure; enzymes also work and proteins fold in nearly water-free glycerol (\hyperlink{ref.gekko.1981.2}{Gekko and Timasheff, 1981}; Section 5.3). In other water-containing solvent mixtures, enzyme activity has been measured down to about \textminus{}100~\textdegree{}C (\hyperlink{ref.bragger.2000.3}{Bragger et~al., 2000}).

Glycerol also has costs. Above about 6.5 M it is mildly chaotropic for some proteins (\hyperlink{ref.cray.2013.3}{Cray et~al., 2013}), and increasing viscosity at low temperature and water content slows protein motions (\hyperlink{ref.fenimore.2002.3}{Fenimore et~al., 2002}). Whether the resulting turnover suffices for trace-gas metabolism is a quantitative question.

Glycerol must also be retained or produced at least as fast as it is lost. \textit{Dunaliella parva} showed no detectable leakage above 0.6 M NaCl (\hyperlink{ref.benamotz.1973.2}{Ben-Amotz and Avron, 1973}). Xerophilic fungal spores produced on glycerol-supplemented media contained up to 189 mg glycerol per gram of dry spores, measured after harvest and freeze-drying. Separate germination assays with glycerol-rich spores reached water activities of 0.637–0.640 (\hyperlink{ref.stevenson.2017b.3}{Stevenson et~al., 2017b}). These results show that organisms can build and hold substantial glycerol pools, complementing the isolated-enzyme experiments. Whether a glycerol-rich cytoplasm preserves enough solvent through dry intervals to resume trace-gas metabolism when temperature or hydration permits may be answered through modeling or when hypothetical Martian life is identified in samples returned in 2031 (\hyperlink{ref.hou.2025.3}{Hou et~al., 2025}).

\pdfbookmark[2]{5.5 Evolutionary opportunity on Mars}{bm11}
\subsection*{5.5 Evolutionary opportunity on Mars}
Measured limits of terrestrial metabolism reflect cells adapted to Earth and may not be the universal limits of life; isolated enzymes already function far below those water activities. Dry-state hydrogenase catalysis, protein folding and catalysis in nearly water-free glycerol, and cells packed with glycerol all occur on Earth. Martian evolution could have combined these abilities in a cytoplasm that stays fluid and uncrowded as it dries. No identified barrier in the laws of physics rules out life evolving to reproduce at the water activities of present-day Mars. The decisive missing demonstration is the integration of these abilities with energy harvesting through respiration, membrane selectivity and maintenance in a cold, dry cell. The terrestrial precedents make this a concrete biochemical hypothesis that can be tested with synthetic biology.

Ancient water–rock reactions supplied H\textsubscript{2} (\hyperlink{ref.ehlmann.2026.2}{Ehlmann and Wordsworth, 2026}), potentially supporting an ancestral hydrogen-based metabolism. Later prolonged drying, punctuated by orbitally driven intervals of greater water availability, could have provided opportunity for activity and selection in desiccating environments (\hyperlink{ref.ehlmann.2026.2}{Ehlmann and Wordsworth, 2026}). Dormancy or refuges would be needed between favorable intervals; elapsed geological time is not equivalent to active generations. On Earth the selective pressure to remain active below a water activity of about 0.6 is weaker: much of Earth is above this threshold and organisms can often wait for water. In the hyperarid Atacama Desert, activity is assumed to be episodic, following rare rains (\hyperlink{ref.schulzemakuch.2018.3}{Schulze-Makuch et~al., 2018}). Mars could have favored extending low-hydration activity much more strongly.

The hypothesis therefore allows two cases: activity confined to humid intervals, and metabolism that harvests usable energy at water activities below known terrestrial cellular limits. Ice, salts and protected pores could support the first without the full adaptations required for the second.

\pdfbookmark[2]{5.6 Metabolic water}{bm12}
\subsection*{5.6 Metabolic water}
Hydrogen metabolism also links energy supply to hydration: each H\textsubscript{2} molecule oxidized aerobically yields one water molecule. Biological consumption of the full inferred residual would return about 2.7 \texttimes{} 10\textsuperscript{6} m\textsuperscript{3} of water per Earth year, recycled from water split by atmospheric photochemistry. Spread over the illustrative occupied area, this is only about 0.06 mg m\textsuperscript{\textminus{}2} per sol. It cannot appreciably humidify the soil: the H\textsubscript{2} supply limits water production, while vapor escapes through the same pores. Ambient vapor, frost and salts dominate the environmental water budget. At Jezero crater, adsorption exchanges about 0.06~g of water per square meter between air and regolith each sol, about 1,000 times the metabolic water of this scenario (\hyperlink{ref.savijarvi.2024.3}{Savijärvi et~al., 2024}).

Relative to a cell's own water, production can be significant. Antarctic uptake rates imply that an average H\textsubscript{2}-oxidizing cell could replace its water in roughly 15 days at 10~\textdegree{}C; at \textminus{}20~\textdegree{}C, production corresponds to about 0.2\% of a 1~\textmu{}m\textsuperscript{3} cell's water per day of continuous activity (\hyperlink{ref.ortiz.2021.3}{Ortiz et~al., 2021}). Shorter active intervals produce less. A glycerol-rich cytoplasm holds less water, so the same production renews a larger fraction. Metabolic water also contributes substantially to intracellular water in growing \textit{Escherichia coli}, although those measurements were made in liquid culture (\hyperlink{ref.kreuzermartin.2006.3}{Kreuzer-Martin et~al., 2006}). In Namib Desert soils, estimated production reaches about 4.5\% of cellular water per day at 30~\textdegree{}C (\hyperlink{ref.tribbia.2026.3}{Tribbia et~al., 2026}).

The benefit depends on retention. Where an extracellular matrix, frost or brine keeps the surroundings nearly as moist as the cell, losses are small and metabolic water could supplement protein hydration. An exposed cell in dry air loses water rapidly; passive exchange cannot sustain a large water-vapor excess without an envelope far more permeable to H\textsubscript{2} than to water. Metabolic water is therefore a possible physiological supplement. Its role depends on retention, temperature, salts and the hydration its enzymes require.

\pdfbookmark[2]{5.7 Hydrogenases in the cold and dry}{bm13}
\subsection*{5.7 Hydrogenases in the cold and dry}
Trace-gas oxidation is already among the most cold- and desiccation-tolerant microbial activities known. Besides activity at \textminus{}20~\textdegree{}C, soil assays at 22~\textdegree{}C show H\textsubscript{2} uptake at water potentials of about \textminus{}70 to \textminus{}100~MPa, corresponding to water activities of about 0.5–0.6, far drier than the usual respiration limit, but uptake ceases after further drying (\hyperlink{ref.reji.2026.3}{Reji et~al., 2026}). At 30~\textdegree{}C, unwetted soils from two Namib fog-zone sites drew H\textsubscript{2} below its atmospheric level after an enriched-H\textsubscript{2} addition; the remaining dry soils did not within 1,500 hours. The sites' low estimated field water activities were not measured during these incubations (\hyperlink{ref.tribbia.2026.3}{Tribbia et~al., 2026}). These observations demonstrate considerable tolerance without establishing activity at the lowest Martian daytime water activities.

The enzyme itself is robust. Huc, a [NiFe]-hydrogenase, is insensitive to O\textsubscript{2} and has a melting temperature of 78~\textdegree{}C (\hyperlink{ref.grinter.2023.3}{Grinter et~al., 2023}); a hydrogenase dried with its cytochrome still activates H\textsubscript{2} (Section 5.3). Direct access from pore gas could let a Mars-adapted hydrogenase avoid the low dissolved H\textsubscript{2} concentration and receive gas faster than an enzyme supplied through water. The useful rate would depend on gas capture, temperature, hydration and the cell's ability to harvest the released energy. Nickel and iron, the catalytic metals of these enzymes, occur together with organics in the nickel-enriched sulfides of Neretva Vallis (\hyperlink{ref.manelski.2026.3}{Manelski et~al., 2026}).

Such enzymes could also help metabolism restart during humid intervals. Where frost persists, material in equilibrium with it can reach water activities of 0.75 at \textminus{}30~\textdegree{}C and 0.82 at \textminus{}20~\textdegree{}C (\hyperlink{ref.murphy.2005.2}{Murphy and Koop, 2005}). At Gale, likely frost is seasonal and very thin, so warm, hydrated windows would be short (\hyperlink{ref.martinez.2016.3}{Martínez et~al., 2016}). Wetter years could lengthen them (\hyperlink{ref.ruiz.2025.3}{Ruíz et~al., 2025}), and calcium perchlorate brines persisted for up to 17 hours in a simulated diurnal cycle (\hyperlink{ref.nuding.2014.3}{Nuding et~al., 2014}). A glycerol cytoplasm (Section 5.4) could take up water at night, with hydrogenases supplying energy during rehydration and morning warming.

Atmospheric H\textsubscript{2} can support persistence as well as growth. Mature \textit{Streptomyces avermitilis} spores oxidized H\textsubscript{2} with a high-affinity hydrogenase. Deleting its genes left vegetative biomass yield unchanged under the tested conditions but reduced spore regeneration about fourfold (\hyperlink{ref.liot.2016.2}{Liot and Constant, 2016}). The proposed Martian metabolism could likewise help preserve cells between opportunities for growth. This survival role is especially relevant where warming and hydration overlap only briefly. At the biochemical level, the [NiFe]-hydrogenase Huc, \textit{bd}-I oxidase and ATP synthase in hydrated liposomes already use atmospheric H\textsubscript{2} to produce adenosine triphosphate (ATP) (\hyperlink{ref.soom.2025.3}{Soom et~al., 2025}). The hypothesis proposes that Martian evolution extended these existing biochemical abilities under stronger selection for dry activity than on Earth.

\pdfbookmark[1]{6 Viking's carbon assimilation experiment}{bm14}
\section*{6 Viking's carbon assimilation experiment}
This proposed metabolism also offers a way to revisit Viking's results. Viking's carbon assimilation experiment fixed a small amount of carbon from \textsuperscript{14}CO\textsubscript{2} and \textsuperscript{14}CO. The first Chryse incubation fixed about 10–30~pmol C in five days, depending on the source gas. After 19 sols of storage and three hours at 175~\textdegree{}C, its signal was about 88\% lower than in the fresh sample, a response originally judged unlikely to be biological (\hyperlink{ref.horowitz.1977.3}{Horowitz et~al., 1977}) but argued in a recent preprint reanalysis to be consistent with biology (\hyperlink{ref.spacek.2026a.3}{Spacek et~al., 2026a}). Its sealed chamber initially contained only an estimated 20~pmol atmospheric H\textsubscript{2}, comparable to the 10–60~pmol needed if the fixed carbon had a formaldehyde-like oxidation state. H\textsubscript{2} availability could therefore have limited assimilation, a hypothesis to be tested with Gungnir (Section 9).

\pdfbookmark[1]{7 The Gale crater CO depletion anomaly}{bm15}
\section*{7 The Gale crater CO depletion anomaly}
Curiosity's Sample Analysis at Mars (SAM) instrument measured 423–813~ppmv CO in 11 samples on sols 46–831, with a pressure-corrected mean of 580 \textpm{} 80~ppmv, where the uncertainty is twice the standard error (\hyperlink{ref.trainer.2019.3}{Trainer et~al., 2019}; Figure 4). Measurements after sol 1000 are excluded because of flagged contamination or instrumental effects. Orbital estimates are about 800~ppmv globally and 960~ppmv at 10–35~km altitude (\hyperlink{ref.smith.2018.3}{Smith et~al., 2018}; \hyperlink{ref.fedorova.2022.3}{Fedorova et~al., 2022}). They were not simultaneous profiles above Gale. Instrumental bias or a process maintaining a vertical gradient could explain the discrepancy (\hyperlink{ref.luo.2026.3}{Luo et~al., 2026}).

CO relative to argon reaches its minimum near cold aphelion; seasonal CO\textsubscript{2} condensation alone cannot change that ratio. The same cold season brings higher relative humidity and likely surface frost, which could favor cellular hydration (\hyperlink{ref.martinez.2016.3}{Martínez et~al., 2016}; \hyperlink{ref.lo.2024.3}{Lo et~al., 2024}). Nine retained SAM samples were collected at night and two by day, without same-sol pairs. The accompanying O\textsubscript{2} variability does not establish the consumption ratio required by CO oxidation (\hyperlink{ref.trainer.2019.3}{Trainer et~al., 2019}; \hyperlink{ref.lo.2024.3}{Lo et~al., 2024}). Circulation could import CO-poor air, while a local sink must compete with replenishment. Simulations replaced air in the northern basin within one sol under the conditions tested (\hyperlink{ref.plagarcia.2019.3}{Pla-García et~al., 2019}). At night, a cold, dense inversion traps near-surface air; near solar longitude 90\textdegree{}, convergent slope flow tended to keep a tracer inside the crater, whereas strong, flushing winds dominated near 270\textdegree{} (\hyperlink{ref.plagarcia.2019.3}{Pla-García et~al., 2019}). Slower mixing in the cold season would lower the uptake needed to maintain a deficit but would equally preserve imported CO-poor air.

\begin{figure*}[tbp]
\centering\fcolorbox{framegray}{white}{\begin{minipage}{\dimexpr\textwidth-2\fboxsep-2\fboxrule\relax}
\centering\includegraphics[width=453.6pt]{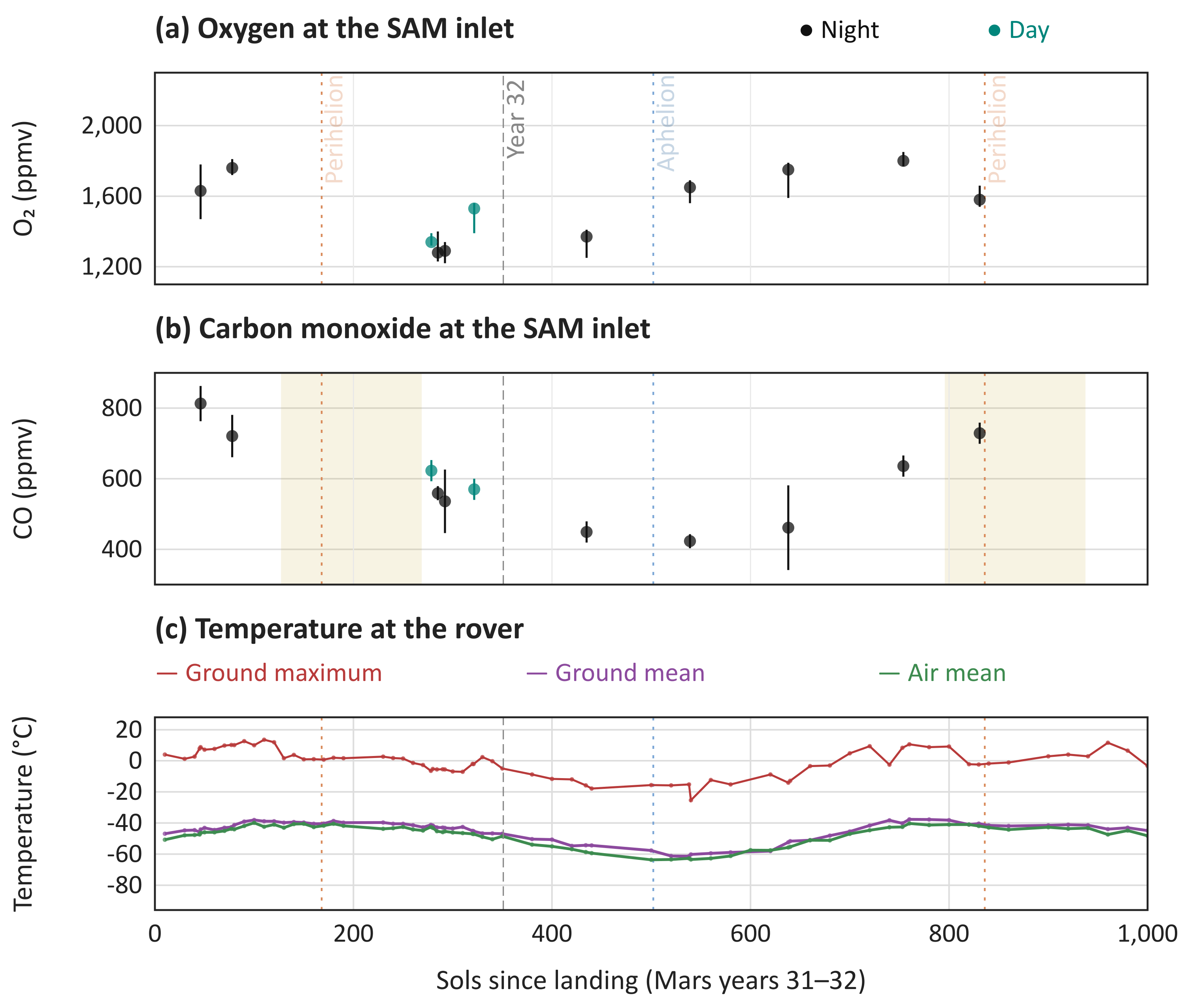}\par\vspace{6pt}
{\raggedright\sffamily\fontsize{7.5}{9.5}\selectfont \textbf{Figure 4.} Atmospheric gases and temperature at Gale crater through sol 1000. Panels (a) and (b) show the original O\textsubscript{2} and CO mixing ratios and their reported uncertainties for the same 11 SAM samples. Teal symbols denote daytime measurements (\hyperlink{ref.trainer.2019.3}{Trainer et~al., 2019}, Table S1). Panel (c) shows daily maximum and mean ground temperatures and mean air temperature from the Rover Environmental Monitoring Station (REMS), sampled every 10–20 sols. Blue and orange dotted lines mark aphelion and perihelion. Gray dashed lines mark the start of Mars year 32. Shading in (b) marks solar longitudes 225–315\textdegree{}, when the modeled daytime boundary layer spends the longest above the crater rim (\hyperlink{ref.fonseca.2018.3}{Fonseca et~al., 2018}).\par}
\end{minipage}}
\end{figure*}
For illustration, at 850~Pa and 220~K, maintaining a 300~ppmv deficit (900~ppmv in incoming air versus 600~ppmv locally) through an equivalent 100~m layer requires about 16–160~nmol CO m\textsuperscript{\textminus{}2} s\textsuperscript{\textminus{}1} for ten- to one-sol replacement. The depleted depth and incoming CO abundance were not measured. The biological case assumes uptake during one tenth of each sol in the upper centimeter at a soil bulk density of 1,500~kg m\textsuperscript{\textminus{}3}. At Antarctic +10~\textdegree{}C assay rates, linearly extrapolated to the assumed CO partial pressure under unsaturated uptake, supplying this flux would require about 5 \texttimes{} 10\textsuperscript{8}–5 \texttimes{} 10\textsuperscript{9} CO-oxidizer cell equivalents per gram. Using \textminus{}20~\textdegree{}C assay rates increases these estimates about 270-fold (\hyperlink{ref.ortiz.2021.3}{Ortiz et~al., 2021}). At 1~\textmu{}m\textsuperscript{3} per cell, the \textminus{}20~\textdegree{}C rates require about 0.14–1.4~cm\textsuperscript{3} of cells per gram of soil, while a gram of the assumed regolith occupies only 0.67~cm\textsuperscript{3}. In the ten-sol case the cells would fill about a fifth of the total soil volume; the one-sol case would require more than twice the entire volume and is physically impossible under these assumptions. In the one-sol case at \textminus{}20~\textdegree{}C assay rates, smaller cells, faster metabolism, a broader metabolic window, or a thicker active layer must be assumed for a physically plausible biological model.

Ground maxima on the sampling dates ranged from about \textminus{}16 to +10~\textdegree{}C, with daily means of \textminus{}61 to \textminus{}40~\textdegree{}C. Across the 11 samples, CO mixing ratios strongly positively correlate with daily maximum ground temperature (Pearson \textit{r} = 0.86; CO/Ar \textit{r} = 0.75). Shared seasonality may account for this relationship; a causal connection remains to be tested. Antarctic soils oxidize CO at \textminus{}20~\textdegree{}C, but a biological explanation must account for limited warm intervals (\hyperlink{ref.ortiz.2021.3}{Ortiz et~al., 2021}; \hyperlink{ref.hutchinson.2026.3}{Hutchinson et~al., 2026}). Adaptation to dry metabolism could extend activity, although whole-cell uptake under the proposed conditions remains unmeasured (Section 5).

In an abiotic explanation, peroxide released from soil could supply hydroxyl radicals that oxidize atmospheric CO (\hyperlink{ref.luo.2026.3}{Luo et~al., 2026}). The illustrative exchange cases require an effective mean OH concentration of about 4 \texttimes{} 10\textsuperscript{6}–4 \texttimes{} 10\textsuperscript{7} molecules cm\textsuperscript{\textminus{}3} throughout the depleted layer, about 400–4,000 times Luo et~al.'s global annual near-surface mean; a thinner reactive layer would require more. That mean is not a local upper limit. Atmospheric peroxide has been detected, but the soil reservoir, release rate and net radical yield at Gale remain unconstrained (\hyperlink{ref.encrenaz.2004.3}{Encrenaz et~al., 2004}, \hyperlink{ref.encrenaz.2019.3}{2019}). However, if warming increased soil peroxide release and thereby OH production, CO depletion should be greater during warmer periods, opposite to the observed pattern, with other controls held constant.

Mineral chemistry also merits testing. CO oxidation on olivine and iron oxides became significant above about 450~K, whereas engineered cobalt oxide nanorods catalyzed it at \textminus{}77~\textdegree{}C (\hyperlink{ref.frankland.2017.3}{Frankland et~al., 2017}; \hyperlink{ref.xie.2009.3}{Xie et~al., 2009}). Sustained uptake by natural Gale minerals at Martian partial pressures remains unmeasured. Mineral photochemistry can fix CO, and perchlorate radiolysis supplies oxidants, but those radiolysis experiments did not measure CO uptake (\hyperlink{ref.hubbard.1979.1}{Hubbard, 1979}; \hyperlink{ref.turner.2016.3}{Turner et~al., 2016}). Here again, thermally activated abiotic reactions typically speed up at higher temperature, and photochemical reactions speed up under stronger irradiation, which on Mars peaks near perihelion, in the warmer season: a sink controlled by such reactions would deplete more CO in warmer periods, the inverse of the observed correlation, if reactant supply and air replenishment remain comparable.

The observations therefore motivate testing a surface sink. Biological uptake has a terrestrial precedent; both biological and chemical explanations need rates compatible with local conditions and observed thermal and moisture dependencies. Simultaneous air and soil-gas profiles, exchange measurements and reaction products would help distinguish them.

\pdfbookmark[1]{8 Could a surface sink be abiotic?}{bm16}
\section*{8 Could a surface sink be abiotic?}
Autoclaved terrestrial soils show no measurable H\textsubscript{2} uptake, while killed soils can release more CO through degradation of organic matter (\hyperlink{ref.ji.2017.3}{Ji et~al., 2017}; \hyperlink{ref.reji.2026.3}{Reji et~al., 2026}; \hyperlink{ref.conrad.1996.1}{Conrad, 1996}). These results support biological uptake in the soils tested.

Perchlorate provides a possible electron acceptor, but its abiotic reduction by H\textsubscript{2} has a large kinetic barrier. At room temperature this reaction has been demonstrated using a rhenium–palladium catalyst in acidic water (pH about 3) under 1~bar H\textsubscript{2}, with pseudo-first-order rate constants of 0.1–0.3 L per hour per gram of catalyst (\hyperlink{ref.hurley.2007.2}{Hurley and Shapley, 2007}). Its favorable energetics do not establish a rate in cold, dry regolith. Ultraviolet light generates oxidants on Mars-analog minerals and in desert soils, but their ability to sustain the proposed H\textsubscript{2} or CO sink requires rate measurements under Martian conditions (\hyperlink{ref.yen.2000.3}{Yen et~al., 2000}; \hyperlink{ref.georgiou.2015.3}{Georgiou et~al., 2015}). Preliminary estimates show that two abiotic routes are orders of magnitude too slow. Peroxide-derived OH would have to reach 400–4,000 times the modeled mean near-surface concentration to sustain the CO sink at Gale. Even if all cosmic-ray energy absorbed in the top meter decomposed perchlorate, the resulting oxidants could account for less than 1\% of the inferred H\textsubscript{2} sink and about 10\textsuperscript{\textminus{}6}–10\textsuperscript{\textminus{}5} of the CO uptake at Gale (\hyperlink{ref.turner.2016.3}{Turner et~al., 2016}). CO oxidation rates measured on olivine and iron oxides above 450~K, extrapolated to Gale ground temperatures, span the required uptake (\hyperlink{ref.frankland.2017.3}{Frankland et~al., 2017}). However, a sink of that size on widespread iron-oxide-bearing dust would rival the global photochemical loss of CO and lower its abundance below the observed range (\hyperlink{ref.luo.2026.3}{Luo et~al., 2026}). Further, both the peroxide and the mineral routes would show a temperature dependence opposite to that of the measured data.

It is not clear to the author which side presents an extraordinary claim that requires extraordinary evidence, a requirement famously presented by Sagan. The author proposes replacing the eliminative induction typically used in astrobiology with inference to the best explanation, which compares how well biological and abiotic claims account for the full set of rates, measurements, products and controls (\hyperlink{ref.spacek.2026a.3}{Spacek et~al., 2026a}).

\pdfbookmark[1]{9 Testing the hypothesis with the Gungnir mission}{bm17}
\section*{9 Testing the hypothesis with the Gungnir mission}
The proposed IMPRESS Gungnir mission would test trace-gas metabolism directly in shallow Martian regolith. IMPRESS is a network of planetary penetrators designed to survey Mars for extant life; its candidate biology payloads include an adaptation of Viking's carbon assimilation experiment (\hyperlink{ref.spacek.2026b.3}{Spacek et~al., 2026b}). Gungnir targets material 1–5~cm below the surface and records its temperature and moisture. A detailed mission plan will be published elsewhere.

Separate incubations would test oxidation and carbon fixation, because carbon labeling alone would not identify which gas supplied the energy for fixation. In an H\textsubscript{2}-oxidation arm, \textsuperscript{3}H\textsubscript{2} would trace hydrogen into tritiated water, while total H\textsubscript{2} and O\textsubscript{2} measurements test net consumption and stoichiometry. In a carbon-fixation arm, \textsuperscript{14}CO\textsubscript{2} supplied with and without added H\textsubscript{2} would test whether H\textsubscript{2} stimulates incorporation of carbon into organic matter, following the Antarctic precedent of \hyperlink{ref.ji.2017.3}{Ji et~al.} (\hyperlink{ref.ji.2017.3}{2017}). In a separate CO-oxidation arm, \textsuperscript{14}CO would trace CO oxidation to \textsuperscript{14}CO\textsubscript{2}, with labeled organic matter recovered as a distinct fraction.

The tritium approach has terrestrial precedents: microorganisms convert tritium-labeled H\textsubscript{2} to tritiated water within the upper centimeters of soil, in laboratory cores and after a field release (\hyperlink{ref.forstel.1986.1}{Förstel, 1986}; \hyperlink{ref.diabate.1988.2}{Diabaté and Honig, 1988}). More recent tritiated-water detectors use granulated scintillators and silicon photomultipliers in compact flow cells (\hyperlink{ref.dixon.2023.3}{Dixon et~al., 2023}).

Isotope tracing needs controls matched to the chemistry. Hydrogenases exchange hydrogen isotopes between H\textsubscript{2} and water without net oxidation (\hyperlink{ref.soffientino.2006.3}{Soffientino et~al., 2006}). Tritiated water can therefore reflect hydrogenase activity without net H\textsubscript{2} oxidation. Gas consumption, product recovery and the response to electron acceptors must be measured together. Comparisons with and without O\textsubscript{2}, and with added perchlorate, would test the coupling between donor consumption and acceptor availability.

Leak checks, instrument blanks, abiotic mineral and salt controls, time-zero recoveries and treated-soil comparisons should accompany each arm. Heating changes mineral surfaces and reactive oxidants as well as biological material, so heat sensitivity alone is not decisive. Recovering gas, water, inorganic-carbon, organic and residual-soil fractions separately would close the mass balance and distinguish production from redistribution of the tracers.

Before flight, calibration should fix sample mass, incubation duration, tracer enrichment and independent replication, and report the smallest recoverable oxidation and fixation rates per gram of regolith with their uncertainties. This requires measured blanks, isotope dilution, product recovery and counting efficiency, plus viable positive controls and independently blinded biological and abiotic samples. Impact tests in Mars analog environments must establish whether heating, compaction and mixing preserve activity and the intended sampling depth. All enrichment, added water and warming during incubation should be recorded to distinguish native rates from stimulated activity. Native-condition assays should be separated from warmed, hydrated or gas-enriched rescue incubations. Detection and inconclusive-result criteria should be specified before the blinded tests; cell-density equivalents require an explicit per-cell activity assumption.

The illustrative warm-window uptake in Section 5.1 provides one calibration benchmark: about 22~pmol H\textsubscript{2} g\textsuperscript{\textminus{}1} h\textsuperscript{\textminus{}1} while active, for a uniformly active 1–5~cm layer with a bulk density of 1,500~kg m\textsuperscript{\textminus{}3}. A local null constrains this scenario only if the recovered sample and incubation represent those active conditions.

The assays provide graded evidence. Tritium exchange requires a catalyst; net H\textsubscript{2} consumption requires an electron acceptor (\hyperlink{ref.haring.1994.2}{Häring and Conrad, 1994}); and H\textsubscript{2}-dependent \textsuperscript{14}C fixation would support coupling between oxidation and carbon assimilation if the controls do not reproduce it. High-affinity uptake to very low gas concentrations would add another biological signature (Section 3). The interpretation would rest on the combined pattern. Biochemical activity alone need not imply living cells because enzymes can outlast their producers (\hyperlink{ref.greening.2015.3}{Greening et~al., 2015}). Recently killed cells, however, imply the existence of a recently active biosphere. A validated null would place an upper bound, with its uncertainty, on the assayed rate in the recovered sample under the tested conditions.

\pdfbookmark[1]{10 Discussion and conclusion}{bm18}
\section*{10 Discussion and conclusion}
Only Viking has searched Mars for extant life, and samples returned by Tianwen-3 may contain it. Gungnir would test directly whether atmospheric H\textsubscript{2} or CO oxidation is coupled to carbon assimilation in regolith 1–5~cm below the surface, even if the metabolism's global effect is small. Separate isotope-tracer incubations, net gas measurements and discriminating controls would distinguish useful coupling from isotope exchange and mineral reactions. A validated uptake-rate limit would also make a null result scientifically useful (Section 9).

On Earth, trace-gas metabolism is widespread in soils and dominates the removal of atmospheric H\textsubscript{2} (Section 2). In the nominal matched-soil comparison, shallow Martian regolith could receive more H\textsubscript{2} and far more CO from the atmosphere than Antarctic soil (Section 3). The H\textsubscript{2} surplus in the model of \hyperlink{ref.luo.2026.3}{Luo et~al.} (\hyperlink{ref.luo.2026.3}{2026}) is consistent with a large sink under stated assumptions, and aerobic H\textsubscript{2} oxidation would also consume O\textsubscript{2} and oppose its slow rise in the model (Section 4). If biology accounted for the full surplus, uptake would be about ten times the upper limit in the model of \hyperlink{ref.sholes.2019.3}{Sholes et~al.} (\hyperlink{ref.sholes.2019.3}{2019}).

Activity in dry, transiently warm regolith would require enzymes that work at low hydration and a cytoplasm that stays fluid, perhaps with glycerol as a co-solvent; activity confined to humid intervals would have a shorter window. Terrestrial enzymes already demonstrate relevant dry-state catalysis, and a hydrated reconstructed system produces ATP using atmospheric H\textsubscript{2} (\hyperlink{ref.soom.2025.3}{Soom et~al., 2025}). Martian evolution could have extended these abilities under stronger selection for dry activity. No identified barrier in the laws of physics rules out life evolving to reproduce at the water activities of present-day Mars. The missing demonstration is a complete system harvesting usable energy at the relevant temperature and hydration (Section 5).

The small carbon fixation in Viking's experiment may have been limited by scarce H\textsubscript{2} in its chamber (Section 6). Gungnir would test H\textsubscript{2} dependence in new samples using incubations with and without added H\textsubscript{2} (Section 9). At Gale crater, a simultaneous vertical CO profile and a constraint on air exchange would help determine whether local uptake maintains the lower CO measured at the surface (Section 7). The terrestrial soil studies favor biological uptake. Preliminary estimates show peroxide-derived OH and radiolytic oxidants to be orders of magnitude too slow, and mineral and ultraviolet routes do not match the temperature dependence of CO depletion (Section 8).

Independent atmospheric tests can strengthen or weaken the large-scale case. Atmospheric models should let H\textsubscript{2} and CO evolve freely and report their full budgets, or impose a global H\textsubscript{2} deposition velocity of about 5 \texttimes{} 10\textsuperscript{\textminus{}4} cm s\textsuperscript{\textminus{}1} and test whether H\textsubscript{2}, CO and O\textsubscript{2} then match the observations. Because terrestrial soil uptake discriminates only weakly against HD (\hyperlink{ref.chen.2015.3}{Chen et~al., 2015}), the D/H ratio of Martian H\textsubscript{2} could differ if soil life removed most of it. Interpreting that ratio would require a coupled isotope budget including water exchange, atmospheric chemistry and the uncertain fractionation associated with escape to space (\hyperlink{ref.clarke.2024.3}{Clarke et~al., 2024}). Nighttime profiles of H\textsubscript{2}, CO and O\textsubscript{2} above and below the ground could reveal a near-surface sink. Atmospheric H\textsubscript{2} depletion alone would be a weak biosignature, and these tests need not precede a direct experiment. If this metabolism is present in the sampled Martian regolith at a detectable rate, the IMPRESS Gungnir mission may find it.

\pdfbookmark[1]{Data availability}{bm19}
\section*{Data availability}
No new experimental observations are reported. Calculations, inputs, code and figure data are available in the accompanying \href{https://doi.org/10.5281/zenodo.24977532}{calculation archive} on Zenodo (\href{https://doi.org/10.5281/zenodo.24977532}{\nolinkurl{doi:10.5281/zenodo.24977532}}). The observations used are taken from the cited literature. The illustrative 90\% surface area is based on the maximum brightness-temperature grid accompanying \hyperlink{ref.piqueux.2024.3}{Piqueux et~al.} (\hyperlink{ref.piqueux.2024.3}{2024}; data \href{https://doi.org/10.7910/DVN/YCNFQL}{\nolinkurl{doi:10.7910/DVN/YCNFQL}}). Figure 4 uses the first 11 gas samples reported by \hyperlink{ref.trainer.2019.3}{Trainer et~al.} (\hyperlink{ref.trainer.2019.3}{2019}, Table S1), archived by \hyperlink{ref.trainer.2019.1}{Trainer} (\hyperlink{ref.trainer.2019.1}{2019}), and calibrated ground and air temperatures from the NASA Planetary Data System Rover Environmental Monitoring Station archive (volume MSLREM\_1001), through sol 1000.

\pdfbookmark[1]{Author contributions}{bm20}
\section*{Author contributions}
JS: Conceptualization, Writing – original draft, Writing – review \& editing, Formal analysis, Investigation, Methodology and Visualization.

\pdfbookmark[1]{Funding}{bm21}
\section*{Funding}
The work was supported by internal funds of the Foundation for Applied Molecular Evolution and IMPRESS Spaceworks Co., which paid the author's salary. No dedicated grant was received. The author declares that this study received funding from IMPRESS Spaceworks Co. The funder had the following involvement with the study: the author, who founded the company, designed, carried out and wrote the study as part of his work there.

\pdfbookmark[1]{Conflict of interest}{bm22}
\section*{Conflict of interest}
Jan Spacek is the founder, a major equity holder and an employee of IMPRESS Spaceworks Co., which intends to develop the proposed Gungnir mission discussed in this article.

\pdfbookmark[1]{Acknowledgments}{bm23}
\section*{Acknowledgments}
This article was inspired by an ongoing debate with Steven A. Benner, partly captured on The Primordial Scoop blog (\href{https://primordialscoop.org/}{\nolinkurl{https://primordialscoop.org/}}). The author also thanks Benner for comments on the manuscript. OpenAI Codex (runtime 0.171.0-alpha.13.2; model gpt-6-astra; \href{https://openai.com/codex/}{\nolinkurl{https://openai.com/codex/}}) and Anthropic Claude Code (Claude Opus 5.5, model claude-opus-5-5, and Claude Fable 5.2, model claude-fable-5-2; \href{https://claude.com/product/claude-code}{\nolinkurl{https://claude.com/product/claude-code}}) assisted with source review, calculation and reference checks, drafting, and document preparation. AI-assisted calculation code and its inputs are included in the calculation archive. The author is responsible for the final text, interpretations and calculations.

\pdfbookmark[1]{References}{bm24}
\section*{References}
{\footnotesize\raggedright\hangindent=10pt\hangafter=1\noindent \hypertarget{ref.azuabustos.2023.3}{}Azua-Bustos, A., Fairén, A. G., González-Silva, C., Prieto-Ballesteros, O., Carrizo, D., Sánchez-García, L., et~al. (2023). Dark microbiome and extremely low organics in Atacama fossil delta unveil Mars life detection limits. Nature Communications 14(1), 808. \href{https://doi.org/10.1038/s41467-023-36172-1}{\nolinkurl{doi:10.1038/s41467-023-36172-1}}\par}\vspace{1.5pt}
{\footnotesize\raggedright\hangindent=10pt\hangafter=1\noindent \hypertarget{ref.bay.2025.3}{}Bay, S. K., Ni, G., Lappan, R., Leung, P. M., Wong, W. W., Ry Holland, S. I., et~al. (2025). Microbial aerotrophy enables continuous primary production in diverse cave ecosystems. Nature Communications 16, 10295. \href{https://doi.org/10.1038/s41467-025-65209-w}{\nolinkurl{doi:10.1038/s41467-025-65209-w}}\par}\vspace{1.5pt}
{\footnotesize\raggedright\hangindent=10pt\hangafter=1\noindent \hypertarget{ref.benamotz.1973.2}{}Ben-Amotz, A., and Avron, M. (1973). The role of glycerol in the osmotic regulation of the halophilic alga \textit{Dunaliella parva}. Plant Physiology 51(5), 875–878. \href{https://doi.org/10.1104/pp.51.5.875}{\nolinkurl{doi:10.1104/pp.51.5.875}}\par}\vspace{1.5pt}
{\footnotesize\raggedright\hangindent=10pt\hangafter=1\noindent \hypertarget{ref.benner.2026.3}{}Benner, S. A., Schulze-Makuch, D., Spacek, J., and Abraham, C. (2026). Viking Mars, now 50 years old, still needs a scientific analysis. Astrobiology 26(2), 148–153. \href{https://doi.org/10.1177/15311074251404929}{\nolinkurl{doi:10.1177/15311074251404929}}\par}\vspace{1.5pt}
{\footnotesize\raggedright\hangindent=10pt\hangafter=1\noindent \hypertarget{ref.bertagni.2021.3}{}Bertagni, M. B., Paulot, F., and Porporato, A. (2021). Moisture fluctuations modulate abiotic and biotic limitations of H\textsubscript{2} soil uptake. Global Biogeochemical Cycles 35(12), e2021GB006987. \href{https://doi.org/10.1029/2021GB006987}{\nolinkurl{doi:10.1029/2021GB006987}}\par}\vspace{1.5pt}
{\footnotesize\raggedright\hangindent=10pt\hangafter=1\noindent \hypertarget{ref.bragger.2000.3}{}Bragger, J. M., Dunn, R. V., and Daniel, R. M. (2000). Enzyme activity down to \textminus{}100~\textdegree{}C. Biochimica et Biophysica Acta – Protein Structure and Molecular Enzymology 1480(1–2), 278–282. \href{https://doi.org/10.1016/S0167-4838(00)00081-9}{\nolinkurl{doi:10.1016/S0167-4838(00)00081-9}}\par}\vspace{1.5pt}
{\footnotesize\raggedright\hangindent=10pt\hangafter=1\noindent \hypertarget{ref.brines.2026a.3}{}Brines, A., López-Valverde, M. A., Funke, B., González-Galindo, F., Aoki, S., Thomas, I. R., et~al. (2026a). Water vapor vertical distribution on Mars after six years of TGO/NOMAD solar occultations: 1. Global climatology. Journal of Geophysical Research: Planets 131, e2024JE008916. \href{https://doi.org/10.1029/2024JE008916}{\nolinkurl{doi:10.1029/2024JE008916}}\par}\vspace{1.5pt}
{\footnotesize\raggedright\hangindent=10pt\hangafter=1\noindent \hypertarget{ref.brines.2026b.3}{}Brines, A., Aoki, S., Daerden, F., Chaffin, M. S., Atwood, S. A., Raghuram, S., et~al. (2026b). Out-of-season water escape during Mars' northern summer triggered by a strong localized dust storm. Communications Earth \& Environment 7, 55. \href{https://doi.org/10.1038/s43247-025-03157-5}{\nolinkurl{doi:10.1038/s43247-025-03157-5}}\par}\vspace{1.5pt}
{\footnotesize\raggedright\hangindent=10pt\hangafter=1\noindent \hypertarget{ref.carrier.2020.3}{}Carrier, B. L., Beaty, D. W., Meyer, M. A., Blank, J. G., Chou, L., DasSarma, S., et~al. (2020). Mars Extant Life: What's Next? Conference Report. Astrobiology 20(6), 785–814. \href{https://doi.org/10.1089/ast.2020.2237}{\nolinkurl{doi:10.1089/ast.2020.2237}}\par}\vspace{1.5pt}
{\footnotesize\raggedright\hangindent=10pt\hangafter=1\noindent \hypertarget{ref.carrier.2026.3}{}Carrier, B. L., Scharf, C. A., Teece, B. L., Butcher, F. E. G., Do, S., Heldmann, J. L., et~al. (2026). Final report of the MEPAG Search for Life Mission Science Analysis Group (SFL-SAG). Astrobiology 26(Suppl. 2), 5S–117S. \href{https://doi.org/10.1177/15311074261484868}{\nolinkurl{doi:10.1177/15311074261484868}}\par}\vspace{1.5pt}
{\footnotesize\raggedright\hangindent=10pt\hangafter=1\noindent \hypertarget{ref.castro.2000.1}{}Castro, G. R. (2000). Properties of soluble {\upalpha}-chymotrypsin in neat glycerol and water. Enzyme and Microbial Technology 27(1–2), 143–150. \href{https://doi.org/10.1016/S0141-0229(00)00197-6}{\nolinkurl{doi:10.1016/S0141-0229(00)00197-6}}\par}\vspace{1.5pt}
{\footnotesize\raggedright\hangindent=10pt\hangafter=1\noindent \hypertarget{ref.castro.2003.2}{}Castro, G. R., and Knubovets, T. (2003). Homogeneous biocatalysis in organic solvents and water-organic mixtures. Critical Reviews in Biotechnology 23(3), 195–231. \href{https://doi.org/10.1080/bty.23.3.195}{\nolinkurl{doi:10.1080/bty.23.3.195}}\par}\vspace{1.5pt}
{\footnotesize\raggedright\hangindent=10pt\hangafter=1\noindent \hypertarget{ref.catling.2009.2}{}Catling, D. C., and Zahnle, K. J. (2009). The planetary air leak. Scientific American 300(5), 36–43. \href{https://doi.org/10.1038/scientificamerican0509-36}{\nolinkurl{doi:10.1038/scientificamerican0509-36}}\par}\vspace{1.5pt}
{\footnotesize\raggedright\hangindent=10pt\hangafter=1\noindent \hypertarget{ref.chen.2015.3}{}Chen, Q., Popa, M. E., Batenburg, A. M., and Röckmann, T. (2015). Isotopic signatures of production and uptake of H\textsubscript{2} by soil. Atmospheric Chemistry and Physics 15(22), 13003–13021. \href{https://doi.org/10.5194/acp-15-13003-2015}{\nolinkurl{doi:10.5194/acp-15-13003-2015}}\par}\vspace{1.5pt}
{\footnotesize\raggedright\hangindent=10pt\hangafter=1\noindent \hypertarget{ref.clark.2016.2}{}Clark, B. C., and Kounaves, S. P. (2016). Evidence for the distribution of perchlorates on Mars. International Journal of Astrobiology 15(4), 311–318. \href{https://doi.org/10.1017/S1473550415000385}{\nolinkurl{doi:10.1017/S1473550415000385}}\par}\vspace{1.5pt}
{\footnotesize\raggedright\hangindent=10pt\hangafter=1\noindent \hypertarget{ref.clarke.2013.3}{}Clarke, A., Morris, G. J., Fonseca, F., Murray, B. J., Acton, E., and Price, H. C. (2013). A low temperature limit for life on Earth. PLoS ONE 8(6), e66207. \href{https://doi.org/10.1371/journal.pone.0066207}{\nolinkurl{doi:10.1371/journal.pone.0066207}}\par}\vspace{1.5pt}
{\footnotesize\raggedright\hangindent=10pt\hangafter=1\noindent \hypertarget{ref.clarke.2024.3}{}Clarke, J. T., Mayyasi, M., Bhattacharyya, D., Chaufray, J.-Y., Schneider, N., Jakosky, B., et~al. (2024). Martian atmospheric hydrogen and deuterium: seasonal changes and paradigm for escape to space. Science Advances 10(30), eadm7499. \href{https://doi.org/10.1126/sciadv.adm7499}{\nolinkurl{doi:10.1126/sciadv.adm7499}}\par}\vspace{1.5pt}
{\footnotesize\raggedright\hangindent=10pt\hangafter=1\noindent \hypertarget{ref.conrad.1996.1}{}Conrad, R. (1996). Soil microorganisms as controllers of atmospheric trace gases (H\textsubscript{2}, CO, CH\textsubscript{4}, OCS, N\textsubscript{2}O, and NO). Microbiological Reviews 60(4), 609–640. \href{https://doi.org/10.1128/mr.60.4.609-640.1996}{\nolinkurl{doi:10.1128/mr.60.4.609-640.1996}}\par}\vspace{1.5pt}
{\footnotesize\raggedright\hangindent=10pt\hangafter=1\noindent \hypertarget{ref.cray.2013.3}{}Cray, J. A., Russell, J. T., Timson, D. J., Singhal, R. S., and Hallsworth, J. E. (2013). A universal measure of chaotropicity and kosmotropicity. Environmental Microbiology 15(1), 287–296. \href{https://doi.org/10.1111/1462-2920.12018}{\nolinkurl{doi:10.1111/1462-2920.12018}}\par}\vspace{1.5pt}
{\footnotesize\raggedright\hangindent=10pt\hangafter=1\noindent \hypertarget{ref.diabate.1988.2}{}Diabaté, S., and Honig, D. (1988). Conversion of molecular tritium to HTO and OBT in plants and soils. Fusion Technology 14(2), 1235–1240. \href{https://doi.org/10.13182/FST88-A25309}{\nolinkurl{doi:10.13182/FST88-A25309}}\par}\vspace{1.5pt}
{\footnotesize\raggedright\hangindent=10pt\hangafter=1\noindent \hypertarget{ref.diender.2015.3}{}Diender, M., Stams, A. J. M., and Sousa, D. Z. (2015). Pathways and bioenergetics of anaerobic carbon monoxide fermentation. Frontiers in Microbiology 6, 1275. \href{https://doi.org/10.3389/fmicb.2015.01275}{\nolinkurl{doi:10.3389/fmicb.2015.01275}}\par}\vspace{1.5pt}
{\footnotesize\raggedright\hangindent=10pt\hangafter=1\noindent \hypertarget{ref.dixon.2023.3}{}Dixon, N. E. J., Monk, S. D., Graham, J., and Cheneler, D. (2023). Laminated Flow-Cell Detector with Granulated Scintillator for the Detection of Tritiated Water. Radiation 3(4), 211–225. \href{https://doi.org/10.3390/radiation3040017}{\nolinkurl{doi:10.3390/radiation3040017}}\par}\vspace{1.5pt}
{\footnotesize\raggedright\hangindent=10pt\hangafter=1\noindent \hypertarget{ref.dmello.1996.3}{}D'Mello, R., Hill, S., and Poole, R. K. (1996). The cytochrome \textit{bd} quinol oxidase in \textit{Escherichia coli} has an extremely high oxygen affinity and two oxygen-binding haems: implications for regulation of activity in vivo by oxygen inhibition. Microbiology 142(4), 755–763. \href{https://doi.org/10.1099/00221287-142-4-755}{\nolinkurl{doi:10.1099/00221287-142-4-755}}\par}\vspace{1.5pt}
{\footnotesize\raggedright\hangindent=10pt\hangafter=1\noindent \hypertarget{ref.ehhalt.2009.2}{}Ehhalt, D. H., and Rohrer, F. (2009). The tropospheric cycle of H\textsubscript{2}: a critical review. Tellus B 61(3), 500–535. \href{https://doi.org/10.1111/j.1600-0889.2009.00416.x}{\nolinkurl{doi:10.1111/j.1600-0889.2009.00416.x}}\par}\vspace{1.5pt}
{\footnotesize\raggedright\hangindent=10pt\hangafter=1\noindent \hypertarget{ref.ehlmann.2026.2}{}Ehlmann, B. L., and Wordsworth, R. D. (2026). Mars' dynamic habitability, past and present. Science 394(6828), 1072–1081. \href{https://doi.org/10.1126/science.adp0865}{\nolinkurl{doi:10.1126/science.adp0865}}\par}\vspace{1.5pt}
{\footnotesize\raggedright\hangindent=10pt\hangafter=1\noindent \hypertarget{ref.encrenaz.2004.3}{}Encrenaz, T., Bézard, B., Greathouse, T. K., Richter, M. J., Lacy, J. H., Atreya, S. K., et~al. (2004). Hydrogen peroxide on Mars: evidence for spatial and seasonal variations. Icarus 170(2), 424–429. \href{https://doi.org/10.1016/j.icarus.2004.05.008}{\nolinkurl{doi:10.1016/j.icarus.2004.05.008}}\par}\vspace{1.5pt}
{\footnotesize\raggedright\hangindent=10pt\hangafter=1\noindent \hypertarget{ref.encrenaz.2019.3}{}Encrenaz, T., Greathouse, T. K., Aoki, S., Daerden, F., Giuranna, M., Forget, F., et~al. (2019). Ground-based infrared mapping of H\textsubscript{2}O\textsubscript{2} on Mars near opposition. Astronomy \& Astrophysics 627, A60. \href{https://doi.org/10.1051/0004-6361/201935300}{\nolinkurl{doi:10.1051/0004-6361/201935300}}\par}\vspace{1.5pt}
{\footnotesize\raggedright\hangindent=10pt\hangafter=1\noindent \hypertarget{ref.ewert.2025.3}{}Ewert, M., Nunn, B. L., Firth, E., and Junge, K. (2025). Metabolic responses, cell recoverability, and protein signatures of three extremophiles: sustained life during long-term subzero incubations. Microorganisms 13(2), 251. \href{https://doi.org/10.3390/microorganisms13020251}{\nolinkurl{doi:10.3390/microorganisms13020251}}\par}\vspace{1.5pt}
{\footnotesize\raggedright\hangindent=10pt\hangafter=1\noindent \hypertarget{ref.fedorova.2022.3}{}Fedorova, A., Trokhimovskiy, A., Lefèvre, F., Olsen, K. S., Korablev, O., Montmessin, F., et~al. (2022). Climatology of the CO vertical distribution on Mars based on ACS TGO measurements. Journal of Geophysical Research: Planets 127(9), e2022JE007195. \href{https://doi.org/10.1029/2022JE007195}{\nolinkurl{doi:10.1029/2022JE007195}}\par}\vspace{1.5pt}
{\footnotesize\raggedright\hangindent=10pt\hangafter=1\noindent \hypertarget{ref.fedorova.2023.3}{}Fedorova, A., Montmessin, F., Trokhimovskiy, A., Luginin, M., Korablev, O., Alday, J., et~al. (2023). A two-Martian years survey of the water vapor saturation state on Mars based on ACS NIR/TGO occultations. Journal of Geophysical Research: Planets 128(1), e2022JE007348. \href{https://doi.org/10.1029/2022JE007348}{\nolinkurl{doi:10.1029/2022JE007348}}\par}\vspace{1.5pt}
{\footnotesize\raggedright\hangindent=10pt\hangafter=1\noindent \hypertarget{ref.fenimore.2002.3}{}Fenimore, P. W., Frauenfelder, H., McMahon, B. H., and Parak, F. G. (2002). Slaving: solvent fluctuations dominate protein dynamics and functions. Proceedings of the National Academy of Sciences of the USA 99(25), 16047–16051. \href{https://doi.org/10.1073/pnas.212637899}{\nolinkurl{doi:10.1073/pnas.212637899}}\par}\vspace{1.5pt}
{\footnotesize\raggedright\hangindent=10pt\hangafter=1\noindent \hypertarget{ref.fonseca.2016.3}{}Fonseca, F., Meneghel, J., Cenard, S., Passot, S., and Morris, G. J. (2016). Determination of intracellular vitrification temperatures for unicellular micro organisms under conditions relevant for cryopreservation. PLoS ONE 11(4), e0152939. \href{https://doi.org/10.1371/journal.pone.0152939}{\nolinkurl{doi:10.1371/journal.pone.0152939}}\par}\vspace{1.5pt}
{\footnotesize\raggedright\hangindent=10pt\hangafter=1\noindent \hypertarget{ref.fonseca.2018.3}{}Fonseca, R. M., Zorzano-Mier, M.-P., and Martín-Torres, J. (2018). Planetary boundary layer and circulation dynamics at Gale Crater, Mars. Icarus 302, 537–559. \href{https://doi.org/10.1016/j.icarus.2017.11.036}{\nolinkurl{doi:10.1016/j.icarus.2017.11.036}}\par}\vspace{1.5pt}
{\footnotesize\raggedright\hangindent=10pt\hangafter=1\noindent \hypertarget{ref.forstel.1986.1}{}Förstel, H. (1986). Uptake of elementary tritium by the soil. Radiation Protection Dosimetry 16(1–2), 75–81. \href{https://doi.org/10.1093/oxfordjournals.rpd.a079718}{\nolinkurl{doi:10.1093/oxfordjournals.rpd.a079718}}\par}\vspace{1.5pt}
{\footnotesize\raggedright\hangindent=10pt\hangafter=1\noindent \hypertarget{ref.frankland.2017.3}{}Frankland, V. L., James, A. D., Carrillo-Sánchez, J. D., Nesvorný, D., Pokorný, P., and Plane, J. M. C. (2017). CO oxidation and O\textsubscript{2} removal on meteoric material in Venus' atmosphere. Icarus 296, 150–162. \href{https://doi.org/10.1016/j.icarus.2017.06.005}{\nolinkurl{doi:10.1016/j.icarus.2017.06.005}}\par}\vspace{1.5pt}
{\footnotesize\raggedright\hangindent=10pt\hangafter=1\noindent \hypertarget{ref.garvin.2024.3}{}Garvin, Z. K., Abades, S. R., Trefault, N., Alfaro, F. D., Sipes, K., Lloyd, K. G., and Onstott, T. C. (2024). Prevalence of trace gas-oxidizing soil bacteria increases with radial distance from Polloquere hot spring within a high-elevation Andean cold desert. The ISME Journal 18(1), wrae062. \href{https://doi.org/10.1093/ismejo/wrae062}{\nolinkurl{doi:10.1093/ismejo/wrae062}}\par}\vspace{1.5pt}
{\footnotesize\raggedright\hangindent=10pt\hangafter=1\noindent \hypertarget{ref.gekko.1981.2}{}Gekko, K., and Timasheff, S. N. (1981). Mechanism of protein stabilization by glycerol: preferential hydration in glycerol-water mixtures. Biochemistry 20(16), 4667–4676. \href{https://doi.org/10.1021/bi00519a023}{\nolinkurl{doi:10.1021/bi00519a023}}\par}\vspace{1.5pt}
{\footnotesize\raggedright\hangindent=10pt\hangafter=1\noindent \hypertarget{ref.georgiou.2015.3}{}Georgiou, C. D., Sun, H. J., McKay, C. P., Grintzalis, K., Papapostolou, I., Zisimopoulos, D., et~al. (2015). Evidence for photochemical production of reactive oxygen species in desert soils. Nature Communications 6, 7100. \href{https://doi.org/10.1038/ncomms8100}{\nolinkurl{doi:10.1038/ncomms8100}}\par}\vspace{1.5pt}
{\footnotesize\raggedright\hangindent=10pt\hangafter=1\noindent \hypertarget{ref.giblin.2000.3}{}Giblin, T. L., Herman, D. C., and Frankenberger, W. T. (2000). Removal of perchlorate from ground water by hydrogen-utilizing bacteria. Journal of Environmental Quality 29(4), 1057–1062. \href{https://doi.org/10.2134/jeq2000.00472425002900040004x}{\nolinkurl{doi:10.2134/jeq2000.00472425002900040004x}}\par}\vspace{1.5pt}
{\footnotesize\raggedright\hangindent=10pt\hangafter=1\noindent \hypertarget{ref.greening.2014.3}{}Greening, C., Berney, M., Hards, K., Cook, G. M., and Conrad, R. (2014). A soil actinobacterium scavenges atmospheric H\textsubscript{2} using two membrane-associated, oxygen-dependent [NiFe] hydrogenases. Proceedings of the National Academy of Sciences of the USA 111(11), 4257–4261. \href{https://doi.org/10.1073/pnas.1320586111}{\nolinkurl{doi:10.1073/pnas.1320586111}}\par}\vspace{1.5pt}
{\footnotesize\raggedright\hangindent=10pt\hangafter=1\noindent \hypertarget{ref.greening.2015.3}{}Greening, C., Constant, P., Hards, K., Morales, S. E., Oakeshott, J. G., Russell, R. J., et~al. (2015). Atmospheric hydrogen scavenging: from enzymes to ecosystems. Applied and Environmental Microbiology 81(4), 1190–1199. \href{https://doi.org/10.1128/AEM.03364-14}{\nolinkurl{doi:10.1128/AEM.03364-14}}\par}\vspace{1.5pt}
{\footnotesize\raggedright\hangindent=10pt\hangafter=1\noindent \hypertarget{ref.grinter.2023.3}{}Grinter, R., Kropp, A., Venugopal, H., Senger, M., Badley, J., Cabotaje, P. R., et~al. (2023). Structural basis for bacterial energy extraction from atmospheric hydrogen. Nature 615, 541–547. \href{https://doi.org/10.1038/s41586-023-05781-7}{\nolinkurl{doi:10.1038/s41586-023-05781-7}}\par}\vspace{1.5pt}
{\footnotesize\raggedright\hangindent=10pt\hangafter=1\noindent \hypertarget{ref.haberle.2001.3}{}Haberle, R. M., McKay, C. P., Schaeffer, J., Cabrol, N. A., Grin, E. A., Zent, A. P., and Quinn, R. (2001). On the possibility of liquid water on present-day Mars. Journal of Geophysical Research: Planets 106(E10), 23317–23326. \href{https://doi.org/10.1029/2000JE001360}{\nolinkurl{doi:10.1029/2000JE001360}}\par}\vspace{1.5pt}
{\footnotesize\raggedright\hangindent=10pt\hangafter=1\noindent \hypertarget{ref.hammer.2009.2}{}Hammer, S., and Levin, I. (2009). Seasonal variation of the molecular hydrogen uptake by soils inferred from continuous atmospheric observations in Heidelberg, southwest Germany. Tellus B 61(3), 556–565. \href{https://doi.org/10.1111/j.1600-0889.2009.00417.x}{\nolinkurl{doi:10.1111/j.1600-0889.2009.00417.x}}\par}\vspace{1.5pt}
{\footnotesize\raggedright\hangindent=10pt\hangafter=1\noindent \hypertarget{ref.haring.1994.2}{}Häring, V., and Conrad, R. (1994). Demonstration of two different H\textsubscript{2}-oxidizing activities in soil using an H\textsubscript{2} consumption and a tritium exchange assay. Biology and Fertility of Soils 17, 125–128. \href{https://doi.org/10.1007/BF00337744}{\nolinkurl{doi:10.1007/BF00337744}}\par}\vspace{1.5pt}
{\footnotesize\raggedright\hangindent=10pt\hangafter=1\noindent \hypertarget{ref.hassler.2014.3}{}Hassler, D. M., Zeitlin, C., Wimmer-Schweingruber, R. F., Ehresmann, B., Rafkin, S., Eigenbrode, J. L., et~al. (2014). Mars' surface radiation environment measured with the Mars Science Laboratory's Curiosity rover. Science 343(6169), 1244797. \href{https://doi.org/10.1126/science.1244797}{\nolinkurl{doi:10.1126/science.1244797}}\par}\vspace{1.5pt}
{\footnotesize\raggedright\hangindent=10pt\hangafter=1\noindent \hypertarget{ref.hecht.2009.3}{}Hecht, M. H., Kounaves, S. P., Quinn, R. C., West, S. J., Young, S. M. M., Ming, D. W., et~al. (2009). Detection of perchlorate and the soluble chemistry of martian soil at the Phoenix lander site. Science 325(5936), 64–67. \href{https://doi.org/10.1126/science.1172466}{\nolinkurl{doi:10.1126/science.1172466}}\par}\vspace{1.5pt}
{\footnotesize\raggedright\hangindent=10pt\hangafter=1\noindent \hypertarget{ref.horowitz.1977.3}{}Horowitz, N. H., Hobby, G. L., and Hubbard, J. S. (1977). Viking on Mars: the carbon assimilation experiments. Journal of Geophysical Research 82(28), 4659–4662. \href{https://doi.org/10.1029/JS082i028p04659}{\nolinkurl{doi:10.1029/JS082i028p04659}}\par}\vspace{1.5pt}
{\footnotesize\raggedright\hangindent=10pt\hangafter=1\noindent \hypertarget{ref.hou.2025.3}{}Hou, Z., Liu, J., Pang, F., Wang, Y., Li, Y., Xu, M., et~al. (2025). In search of signs of life on Mars with China's sample return mission Tianwen-3. Nature Astronomy 9(6), 783–792. \href{https://doi.org/10.1038/s41550-025-02572-0}{\nolinkurl{doi:10.1038/s41550-025-02572-0}}\par}\vspace{1.5pt}
{\footnotesize\raggedright\hangindent=10pt\hangafter=1\noindent \hypertarget{ref.hubbard.1979.1}{}Hubbard, J. S. (1979). Laboratory simulations of the pyrolytic release experiments: an interim report. Journal of Molecular Evolution 14(1–3), 211–221. \href{https://doi.org/10.1007/BF01732379}{\nolinkurl{doi:10.1007/BF01732379}}\par}\vspace{1.5pt}
{\footnotesize\raggedright\hangindent=10pt\hangafter=1\noindent \hypertarget{ref.hurley.2007.2}{}Hurley, K. D., and Shapley, J. R. (2007). Efficient heterogeneous catalytic reduction of perchlorate in water. Environmental Science \& Technology 41(6), 2044–2049. \href{https://doi.org/10.1021/es0624218}{\nolinkurl{doi:10.1021/es0624218}}\par}\vspace{1.5pt}
{\footnotesize\raggedright\hangindent=10pt\hangafter=1\noindent \hypertarget{ref.hurowitz.2025.3}{}Hurowitz, J. A., Tice, M. M., Allwood, A. C., Cable, M. L., Hand, K. P., Murphy, A. E., et~al. (2025). Redox-driven mineral and organic associations in Jezero Crater, Mars. Nature 645, 332–340. \href{https://doi.org/10.1038/s41586-025-09413-0}{\nolinkurl{doi:10.1038/s41586-025-09413-0}}\par}\vspace{1.5pt}
{\footnotesize\raggedright\hangindent=10pt\hangafter=1\noindent \hypertarget{ref.hutchinson.2026.3}{}Hutchinson, T. F., Holland, S. R., Clarke, D. A., Ricci, F., Jirapanjawat, T., Leung, P. M., et~al. (2026). Resilient Antarctic soil bacteria consume trace gases across wide temperature ranges. The ISME Journal 20(1), wrag020. \href{https://doi.org/10.1093/ismejo/wrag020}{\nolinkurl{doi:10.1093/ismejo/wrag020}}\par}\vspace{1.5pt}
{\footnotesize\raggedright\hangindent=10pt\hangafter=1\noindent \hypertarget{ref.jakobsen.2016.3}{}Jakobsen, B., Sanz, A., Niss, K., Hecksher, T., Pedersen, I. H., Rasmussen, T., et~al. (2016). Thermalization calorimetry: a simple method for investigating glass transition and crystallization of supercooled liquids. AIP Advances 6(5), 055019. \href{https://doi.org/10.1063/1.4952404}{\nolinkurl{doi:10.1063/1.4952404}}\par}\vspace{1.5pt}
{\footnotesize\raggedright\hangindent=10pt\hangafter=1\noindent \hypertarget{ref.ji.2017.3}{}Ji, M., Greening, C., Vanwonterghem, I., Carere, C. R., Bay, S. K., Steen, J. A., et~al. (2017). Atmospheric trace gases support primary production in Antarctic desert surface soil. Nature 552, 400–403. \href{https://doi.org/10.1038/nature25014}{\nolinkurl{doi:10.1038/nature25014}}\par}\vspace{1.5pt}
{\footnotesize\raggedright\hangindent=10pt\hangafter=1\noindent \hypertarget{ref.jordaan.2020.3}{}Jordaan, K., Lappan, R., Dong, X., Aitkenhead, I. J., Bay, S. K., Chiri, E., et~al. (2020). Hydrogen-oxidizing bacteria are abundant in desert soils and strongly stimulated by hydration. mSystems 5(6), e01131-20. \href{https://doi.org/10.1128/mSystems.01131-20}{\nolinkurl{doi:10.1128/mSystems.01131-20}}\par}\vspace{1.5pt}
{\footnotesize\raggedright\hangindent=10pt\hangafter=1\noindent \hypertarget{ref.kimura.1979.3}{}Kimura, K., Suzuki, A., Inokuchi, H., and Yagi, T. (1979). Hydrogenase activity in the dry state: isotope exchange and reversible oxidoreduction of cytochrome c\textsubscript{3}. Biochimica et Biophysica Acta – Enzymology 567(1), 96–105. \href{https://doi.org/10.1016/0005-2744(79)90176-1}{\nolinkurl{doi:10.1016/0005-2744(79)90176-1}}\par}\vspace{1.5pt}
{\footnotesize\raggedright\hangindent=10pt\hangafter=1\noindent \hypertarget{ref.knubovets.1999.3}{}Knubovets, T., Osterhout, J. J., Connolly, P. J., and Klibanov, A. M. (1999). Structure, thermostability, and conformational flexibility of hen egg-white lysozyme dissolved in glycerol. Proceedings of the National Academy of Sciences of the USA 96(4), 1262–1267. \href{https://doi.org/10.1073/pnas.96.4.1262}{\nolinkurl{doi:10.1073/pnas.96.4.1262}}\par}\vspace{1.5pt}
{\footnotesize\raggedright\hangindent=10pt\hangafter=1\noindent \hypertarget{ref.krasnopolsky.2019.1}{}Krasnopolsky, V. A. (2019). Photochemical modeling. In Spectroscopy and Photochemistry of Planetary Atmospheres and Ionospheres: Mars, Venus, Titan, Triton and Pluto, pp. 140–154. Cambridge University Press. \href{https://doi.org/10.1017/9781316535561.011}{\nolinkurl{doi:10.1017/9781316535561.011}}\par}\vspace{1.5pt}
{\footnotesize\raggedright\hangindent=10pt\hangafter=1\noindent \hypertarget{ref.krasnopolsky.2001.2}{}Krasnopolsky, V. A., and Feldman, P. D. (2001). Detection of molecular hydrogen in the atmosphere of Mars. Science 294(5548), 1914–1917. \href{https://doi.org/10.1126/science.1065569}{\nolinkurl{doi:10.1126/science.1065569}}\par}\vspace{1.5pt}
{\footnotesize\raggedright\hangindent=10pt\hangafter=1\noindent \hypertarget{ref.kreuzermartin.2006.3}{}Kreuzer-Martin, H. W., Lott, M. J., Ehleringer, J. R., and Hegg, E. L. (2006). Metabolic processes account for the majority of the intracellular water in log-phase \textit{Escherichia coli} cells as revealed by hydrogen isotopes. Biochemistry 45(45), 13622–13630. \href{https://doi.org/10.1021/bi0609164}{\nolinkurl{doi:10.1021/bi0609164}}\par}\vspace{1.5pt}
{\footnotesize\raggedright\hangindent=10pt\hangafter=1\noindent \hypertarget{ref.lind.2004.3}{}Lind, P. A., Daniel, R. M., Monk, C., and Dunn, R. V. (2004). Esterase catalysis of substrate vapour: enzyme activity occurs at very low hydration. Biochimica et Biophysica Acta – Proteins and Proteomics 1702(1), 103–110. \href{https://doi.org/10.1016/j.bbapap.2004.08.005}{\nolinkurl{doi:10.1016/j.bbapap.2004.08.005}}\par}\vspace{1.5pt}
{\footnotesize\raggedright\hangindent=10pt\hangafter=1\noindent \hypertarget{ref.liot.2016.2}{}Liot, Q., and Constant, P. (2016). Breathing air to save energy – new insights into the ecophysiological role of high-affinity [NiFe]-hydrogenase in \textit{Streptomyces avermitilis}. MicrobiologyOpen 5(1), 47–59. \href{https://doi.org/10.1002/mbo3.310}{\nolinkurl{doi:10.1002/mbo3.310}}\par}\vspace{1.5pt}
{\footnotesize\raggedright\hangindent=10pt\hangafter=1\noindent \hypertarget{ref.liu.2018.3}{}Liu, L., Zhuang, Q., Zhu, Q., Liu, S., van Asperen, H., and Pihlatie, M. (2018). Global soil consumption of atmospheric carbon monoxide: an analysis using a process-based biogeochemistry model. Atmospheric Chemistry and Physics 18, 7913–7931. \href{https://doi.org/10.5194/acp-18-7913-2018}{\nolinkurl{doi:10.5194/acp-18-7913-2018}}\par}\vspace{1.5pt}
{\footnotesize\raggedright\hangindent=10pt\hangafter=1\noindent \hypertarget{ref.lo.2024.3}{}Lo, D. Y., Atreya, S. K., Wong, M. H., Trainer, M. G., Franz, H. B., McConnochie, T. H., et~al. (2024). Evaluating atmospheric and surface drivers for O\textsubscript{2} variations at Gale crater as observed by MSL SAM. The Planetary Science Journal 5(3), 65. \href{https://doi.org/10.3847/PSJ/ad251b}{\nolinkurl{doi:10.3847/PSJ/ad251b}}\par}\vspace{1.5pt}
{\footnotesize\raggedright\hangindent=10pt\hangafter=1\noindent \hypertarget{ref.luo.2026.3}{}Luo, Y., Forget, F., and Lefèvre, F. (2026). Revisiting the CO\textsubscript{2} stability problem of the Martian atmosphere with a three-dimensional climate-photochemistry model. Icarus 457, 117170. \href{https://doi.org/10.1016/j.icarus.2026.117170}{\nolinkurl{doi:10.1016/j.icarus.2026.117170}}\par}\vspace{1.5pt}
{\footnotesize\raggedright\hangindent=10pt\hangafter=1\noindent \hypertarget{ref.lynch.2014.3}{}Lynch, R. C., Darcy, J. L., Kane, N. C., Nemergut, D. R., and Schmidt, S. K. (2014). Metagenomic evidence for metabolism of trace atmospheric gases by high-elevation desert Actinobacteria. Frontiers in Microbiology 5, 698. \href{https://doi.org/10.3389/fmicb.2014.00698}{\nolinkurl{doi:10.3389/fmicb.2014.00698}}\par}\vspace{1.5pt}
{\footnotesize\raggedright\hangindent=10pt\hangafter=1\noindent \hypertarget{ref.lynch.2012.3}{}Lynch, R. C., King, A. J., Farías, M. E., Sowell, P., Vitry, C., and Schmidt, S. K. (2012). The potential for microbial life in the highest-elevation (>6000~m.a.s.l.) mineral soils of the Atacama region. Journal of Geophysical Research: Biogeosciences 117(G2), G02028. \href{https://doi.org/10.1029/2012JG001961}{\nolinkurl{doi:10.1029/2012JG001961}}\par}\vspace{1.5pt}
{\footnotesize\raggedright\hangindent=10pt\hangafter=1\noindent \hypertarget{ref.manelski.2026.3}{}Manelski, H. T., Wiens, R. C., Broz, A., Hurowitz, J. A., Tice, M., Clegg, S., et~al. (2026). Strong nickel enrichment co-located with redox-organic interactions in Neretva Vallis, Mars. Nature Communications 17, 2705. \href{https://doi.org/10.1038/s41467-026-70081-3}{\nolinkurl{doi:10.1038/s41467-026-70081-3}}\par}\vspace{1.5pt}
{\footnotesize\raggedright\hangindent=10pt\hangafter=1\noindent \hypertarget{ref.martinez.2016.3}{}Martínez, G. M., Fischer, E., Rennó, N. O., Sebastián, E., Kemppinen, O., Bridges, N. T., et~al. (2016). Likely frost events at Gale crater: analysis from MSL/REMS measurements. Icarus 280, 93–102. \href{https://doi.org/10.1016/j.icarus.2015.12.004}{\nolinkurl{doi:10.1016/j.icarus.2015.12.004}}\par}\vspace{1.5pt}
{\footnotesize\raggedright\hangindent=10pt\hangafter=1\noindent \hypertarget{ref.mayyasi.2023.3}{}Mayyasi, M., Clarke, J., Chaufray, J.-Y., Kass, D., Bougher, S., Bhattacharyya, D., et~al. (2023). Solar cycle and seasonal variability of H in the upper atmosphere of Mars. Icarus 393, 115293. \href{https://doi.org/10.1016/j.icarus.2022.115293}{\nolinkurl{doi:10.1016/j.icarus.2022.115293}}\par}\vspace{1.5pt}
{\footnotesize\raggedright\hangindent=10pt\hangafter=1\noindent \hypertarget{ref.mellon.2025.3}{}Mellon, M. T., Aksay, A. F., Sizemore, H. G., and McKay, C. P. (2025). Humidity enhancement in dry permafrost: The effects of temperature cycles on habitability. Astrobiology 25(4), 309–321. \href{https://doi.org/10.1089/ast.2024.0148}{\nolinkurl{doi:10.1089/ast.2024.0148}}\par}\vspace{1.5pt}
{\footnotesize\raggedright\hangindent=10pt\hangafter=1\noindent \hypertarget{ref.meredith.2014.3}{}Meredith, L. K., Commane, R., Munger, J. W., Dunn, A., Tang, J., Wofsy, S. C., and Prinn, R. G. (2014). Ecosystem fluxes of hydrogen: a comparison of flux-gradient methods. Atmospheric Measurement Techniques 7(9), 2787–2805. \href{https://doi.org/10.5194/amt-7-2787-2014}{\nolinkurl{doi:10.5194/amt-7-2787-2014}}\par}\vspace{1.5pt}
{\footnotesize\raggedright\hangindent=10pt\hangafter=1\noindent \hypertarget{ref.monterroso.2024.3}{}Monterroso, B., Margolin, W., Boersma, A. J., Rivas, G., Poolman, B., and Zorrilla, S. (2024). Macromolecular crowding, phase separation, and homeostasis in the orchestration of bacterial cellular functions. Chemical Reviews 124(4), 1899–1949. \href{https://doi.org/10.1021/acs.chemrev.3c00622}{\nolinkurl{doi:10.1021/acs.chemrev.3c00622}}\par}\vspace{1.5pt}
{\footnotesize\raggedright\hangindent=10pt\hangafter=1\noindent \hypertarget{ref.munozcaro.2006.3}{}Muñoz Caro, G. M., Mateo-Martí, E., and Martínez-Frías, J. (2006). Near-UV transmittance of basalt dust as an analog of the martian regolith: implications for sensor calibration and astrobiology. Sensors 6(6), 688–696. \href{https://doi.org/10.3390/s6060688}{\nolinkurl{doi:10.3390/s6060688}}\par}\vspace{1.5pt}
{\footnotesize\raggedright\hangindent=10pt\hangafter=1\noindent \hypertarget{ref.murphy.2005.2}{}Murphy, D. M., and Koop, T. (2005). Review of the vapour pressures of ice and supercooled water for atmospheric applications. Quarterly Journal of the Royal Meteorological Society 131, 1539–1565. \href{https://doi.org/10.1256/qj.04.94}{\nolinkurl{doi:10.1256/qj.04.94}}\par}\vspace{1.5pt}
{\footnotesize\raggedright\hangindent=10pt\hangafter=1\noindent \hypertarget{ref.mykytczuk.2013.3}{}Mykytczuk, N. C. S., Foote, S. J., Omelon, C. R., Southam, G., Greer, C. W., and Whyte, L. G. (2013). Bacterial growth at \textminus{}15~\textdegree{}C; molecular insights from the permafrost bacterium \textit{Planococcus halocryophilus} Or1. The ISME Journal 7, 1211–1226. \href{https://doi.org/10.1038/ismej.2013.8}{\nolinkurl{doi:10.1038/ismej.2013.8}}\par}\vspace{1.5pt}
{\footnotesize\raggedright\hangindent=10pt\hangafter=1\noindent \hypertarget{ref.nasascienceeditorialteam.2026.1}{}NASA Science Editorial Team (2026). NASA Begins Implementation for ESA's Rosalind Franklin Mission to Mars. NASA Science, 16 April 2026. Accessed 5 December 2026. \href{https://science.nasa.gov/blogs/mars-rosa/2026/04/16/nasa-begins-implementation-for-esas-rosalind-franklin-mission-to-mars/}{\nolinkurl{https://science.nasa.gov/blogs/mars-rosa/2026/04/16/nasa-begins-implementation-for-esas-rosalind-franklin-mission-to-mars/}}\par}\vspace{1.5pt}
{\footnotesize\raggedright\hangindent=10pt\hangafter=1\noindent \hypertarget{ref.novelli.1999.3}{}Novelli, P. C., Lang, P. M., Masarie, K. A., Hurst, D. F., Myers, R., and Elkins, J. W. (1999). Molecular hydrogen in the troposphere: global distribution and budget. Journal of Geophysical Research: Atmospheres 104(D23), 30427–30444. \href{https://doi.org/10.1029/1999JD900788}{\nolinkurl{doi:10.1029/1999JD900788}}\par}\vspace{1.5pt}
{\footnotesize\raggedright\hangindent=10pt\hangafter=1\noindent \hypertarget{ref.nuding.2014.3}{}Nuding, D. L., Rivera-Valentin, E. G., Davis, R. D., Gough, R. V., Chevrier, V. F., and Tolbert, M. A. (2014). Deliquescence and efflorescence of calcium perchlorate: an investigation of stable aqueous solutions relevant to Mars. Icarus 243, 420–428. \href{https://doi.org/10.1016/j.icarus.2014.08.036}{\nolinkurl{doi:10.1016/j.icarus.2014.08.036}}\par}\vspace{1.5pt}
{\footnotesize\raggedright\hangindent=10pt\hangafter=1\noindent \hypertarget{ref.ortiz.2021.3}{}Ortiz, M., Leung, P. M., Shelley, G., Jirapanjawat, T., Nauer, P. A., Van Goethem, M. W., et~al. (2021). Multiple energy sources and metabolic strategies sustain microbial diversity in Antarctic desert soils. Proceedings of the National Academy of Sciences of the USA 118(45), e2025322118. \href{https://doi.org/10.1073/pnas.2025322118}{\nolinkurl{doi:10.1073/pnas.2025322118}}\par}\vspace{1.5pt}
{\footnotesize\raggedright\hangindent=10pt\hangafter=1\noindent \hypertarget{ref.oulkadi.2014.3}{}Oulkadi, D., Banon, S., Mustin, C., and Etienne, M. (2014). Local pH measurement at wet mineral-bacteria/air interface. Electrochemistry Communications 44, 1–3. \href{https://doi.org/10.1016/j.elecom.2014.04.001}{\nolinkurl{doi:10.1016/j.elecom.2014.04.001}}\par}\vspace{1.5pt}
{\footnotesize\raggedright\hangindent=10pt\hangafter=1\noindent \hypertarget{ref.ouyang.2025.3}{}Ouyang, Z., Jackson, R. B., Saunois, M., Canadell, J. G., Zhao, Y., Morfopoulos, C., et~al. (2025). The global hydrogen budget. Nature 648, 616–624. \href{https://doi.org/10.1038/s41586-025-09806-1}{\nolinkurl{doi:10.1038/s41586-025-09806-1}}\par}\vspace{1.5pt}
{\footnotesize\raggedright\hangindent=10pt\hangafter=1\noindent \hypertarget{ref.parrello.2016.3}{}Parrello, D., Zegeye, A., Mustin, C., and Billard, P. (2016). Siderophore-mediated iron dissolution from nontronites is controlled by mineral cristallochemistry. Frontiers in Microbiology 7, 423. \href{https://doi.org/10.3389/fmicb.2016.00423}{\nolinkurl{doi:10.3389/fmicb.2016.00423}}\par}\vspace{1.5pt}
{\footnotesize\raggedright\hangindent=10pt\hangafter=1\noindent \hypertarget{ref.pavlov.2026.3}{}Pavlov, A. A., Freissinet, C., Glavin, D. P., House, C. H., Stern, J. C., McAdam, A. C., et~al. (2026). Does the Measured Abundance Suggest a Biological Origin for the Ancient Alkanes Preserved in a Martian Mudstone? Astrobiology 26(2), 154–161. \href{https://doi.org/10.1177/15311074261417879}{\nolinkurl{doi:10.1177/15311074261417879}}\par}\vspace{1.5pt}
{\footnotesize\raggedright\hangindent=10pt\hangafter=1\noindent \hypertarget{ref.pihlatie.2016.3}{}Pihlatie, M., Rannik, Ü., Haapanala, S., Peltola, O., Shurpali, N., Martikainen, P. J., et~al. (2016). Seasonal and diurnal variation in CO fluxes from an agricultural bioenergy crop. Biogeosciences 13(19), 5471–5485. \href{https://doi.org/10.5194/bg-13-5471-2016}{\nolinkurl{doi:10.5194/bg-13-5471-2016}}\par}\vspace{1.5pt}
{\footnotesize\raggedright\hangindent=10pt\hangafter=1\noindent \hypertarget{ref.piqueux.2024.3}{}Piqueux, S., Kass, D. M., Kleinböhl, A., Slipski, M., Hayne, P. O., McCleese, D. J., et~al. (2024). Mars thermal inertia and surface temperatures by the Mars Climate Sounder. Icarus 419, 115851. \href{https://doi.org/10.1016/j.icarus.2023.115851}{\nolinkurl{doi:10.1016/j.icarus.2023.115851}}\par}\vspace{1.5pt}
{\footnotesize\raggedright\hangindent=10pt\hangafter=1\noindent \hypertarget{ref.plagarcia.2019.3}{}Pla-García, J., Rafkin, S. C. R., Karatekin, Ö., and Gloesener, E. (2019). Comparing MSL Curiosity rover TLS-SAM methane measurements with Mars Regional Atmospheric Modeling System atmospheric transport experiments. Journal of Geophysical Research: Planets 124(8), 2141–2167. \href{https://doi.org/10.1029/2018JE005824}{\nolinkurl{doi:10.1029/2018JE005824}}\par}\vspace{1.5pt}
{\footnotesize\raggedright\hangindent=10pt\hangafter=1\noindent \hypertarget{ref.price.2004.2}{}Price, P. B., and Sowers, T. (2004). Temperature dependence of metabolic rates for microbial growth, maintenance, and survival. Proceedings of the National Academy of Sciences of the USA 101(13), 4631–4636. \href{https://doi.org/10.1073/pnas.0400522101}{\nolinkurl{doi:10.1073/pnas.0400522101}}\par}\vspace{1.5pt}
{\footnotesize\raggedright\hangindent=10pt\hangafter=1\noindent \hypertarget{ref.raghavendra.2026.3}{}Raghavendra, J. B., Zorzano, M.-P., and Martín-Torres, J. (2026). Growth of microorganisms in a Martian regolith simulant at reduced water activity. Scientific Reports 16, 7499. \href{https://doi.org/10.1038/s41598-026-35595-2}{\nolinkurl{doi:10.1038/s41598-026-35595-2}}\par}\vspace{1.5pt}
{\footnotesize\raggedright\hangindent=10pt\hangafter=1\noindent \hypertarget{ref.rariy.1997.2}{}Rariy, R. V., and Klibanov, A. M. (1997). Correct protein folding in glycerol. Proceedings of the National Academy of Sciences of the USA 94(25), 13520–13523. \href{https://doi.org/10.1073/pnas.94.25.13520}{\nolinkurl{doi:10.1073/pnas.94.25.13520}}\par}\vspace{1.5pt}
{\footnotesize\raggedright\hangindent=10pt\hangafter=1\noindent \hypertarget{ref.ray.2022.3}{}Ray, A. E., Zaugg, J., Benaud, N., Chelliah, D. S., Bay, S., Wong, H. L., et~al. (2022). Atmospheric chemosynthesis is phylogenetically and geographically widespread and contributes significantly to carbon fixation throughout cold deserts. The ISME Journal 16(11), 2547–2560. \href{https://doi.org/10.1038/s41396-022-01298-5}{\nolinkurl{doi:10.1038/s41396-022-01298-5}}\par}\vspace{1.5pt}
{\footnotesize\raggedright\hangindent=10pt\hangafter=1\noindent \hypertarget{ref.reji.2026.3}{}Reji, L., Bertagni, M. B., Paulot, F., Qin, Q., and Zhang, X. (2026). Global implications of a low soil moisture threshold for microbial hydrogen uptake. Nature Communications 17, 515. \href{https://doi.org/10.1038/s41467-025-67208-3}{\nolinkurl{doi:10.1038/s41467-025-67208-3}}\par}\vspace{1.5pt}
{\footnotesize\raggedright\hangindent=10pt\hangafter=1\noindent \hypertarget{ref.rhee.2006.3}{}Rhee, T. S., Brenninkmeijer, C. A. M., and Röckmann, T. (2006). The overwhelming role of soils in the global atmospheric hydrogen cycle. Atmospheric Chemistry and Physics 6(6), 1611–1625. \href{https://doi.org/10.5194/acp-6-1611-2006}{\nolinkurl{doi:10.5194/acp-6-1611-2006}}\par}\vspace{1.5pt}
{\footnotesize\raggedright\hangindent=10pt\hangafter=1\noindent \hypertarget{ref.ry.2012.3}{}Røy, H., Kallmeyer, J., Adhikari, R. R., Pockalny, R., Jørgensen, B. B., and D'Hondt, S. (2012). Aerobic microbial respiration in 86-million-year-old deep-sea red clay. Science 336(6083), 922–925. \href{https://doi.org/10.1126/science.1219424}{\nolinkurl{doi:10.1126/science.1219424}}\par}\vspace{1.5pt}
{\footnotesize\raggedright\hangindent=10pt\hangafter=1\noindent \hypertarget{ref.ruiz.2025.3}{}Ruíz, M., Sebastián-Martínez, E., Rodríguez-Manfredi, J. A., Pla-García, J., de la Torre-Juárez, M., and Rafkin, S. C. R. (2025). Meteorological changes across Curiosity rover's traverse using REMS measurements and comparisons between measurements and MRAMS model results. Remote Sensing 17(3), 368. \href{https://doi.org/10.3390/rs17030368}{\nolinkurl{doi:10.3390/rs17030368}}\par}\vspace{1.5pt}
{\footnotesize\raggedright\hangindent=10pt\hangafter=1\noindent \hypertarget{ref.sander.2023.1}{}Sander, R. (2023). Compilation of Henry's law constants (version 5.0.0) for water as solvent. Atmospheric Chemistry and Physics 23, 10901–12440. \href{https://doi.org/10.5194/acp-23-10901-2023}{\nolinkurl{doi:10.5194/acp-23-10901-2023}}\par}\vspace{1.5pt}
{\footnotesize\raggedright\hangindent=10pt\hangafter=1\noindent \hypertarget{ref.savijarvi.2015.3}{}Savijärvi, H. I., Harri, A.-M., and Kemppinen, O. (2015). Mars Science Laboratory diurnal moisture observations and column simulations. Journal of Geophysical Research: Planets 120(5), 1011–1021. \href{https://doi.org/10.1002/2014JE004732}{\nolinkurl{doi:10.1002/2014JE004732}}\par}\vspace{1.5pt}
{\footnotesize\raggedright\hangindent=10pt\hangafter=1\noindent \hypertarget{ref.savijarvi.2024.3}{}Savijärvi, H., Polkko, J., Hieta, M., Martínez, G., Zorzano, M.-P., Tamppari, L., and Harri, A.-M. (2024). Moisture cycles in Jezero crater, Mars. Icarus 423, 116283. \href{https://doi.org/10.1016/j.icarus.2024.116283}{\nolinkurl{doi:10.1016/j.icarus.2024.116283}}\par}\vspace{1.5pt}
{\footnotesize\raggedright\hangindent=10pt\hangafter=1\noindent \hypertarget{ref.schmitt.2009.3}{}Schmitt, S., Hanselmann, A., Wollschläger, U., Hammer, S., and Levin, I. (2009). Investigation of parameters controlling the soil sink of atmospheric molecular hydrogen. Tellus B 61(2), 416–423. \href{https://doi.org/10.1111/j.1600-0889.2008.00402.x}{\nolinkurl{doi:10.1111/j.1600-0889.2008.00402.x}}\par}\vspace{1.5pt}
{\footnotesize\raggedright\hangindent=10pt\hangafter=1\noindent \hypertarget{ref.schulzemakuch.2018.3}{}Schulze-Makuch, D., Wagner, D., Kounaves, S. P., Mangelsdorf, K., Devine, K. G., de Vera, J.-P., et~al. (2018). Transitory microbial habitat in the hyperarid Atacama Desert. Proceedings of the National Academy of Sciences of the USA 115(11), 2670–2675. \href{https://doi.org/10.1073/pnas.1714341115}{\nolinkurl{doi:10.1073/pnas.1714341115}}\par}\vspace{1.5pt}
{\footnotesize\raggedright\hangindent=10pt\hangafter=1\noindent \hypertarget{ref.sholes.2019.3}{}Sholes, S. F., Krissansen-Totton, J., and Catling, D. C. (2019). A maximum subsurface biomass on Mars from untapped free energy: CO and H\textsubscript{2} as potential antibiosignatures. Astrobiology 19(5), 655–668. \href{https://doi.org/10.1089/ast.2018.1835}{\nolinkurl{doi:10.1089/ast.2018.1835}}\par}\vspace{1.5pt}
{\footnotesize\raggedright\hangindent=10pt\hangafter=1\noindent \hypertarget{ref.smith.2018.3}{}Smith, M. D., Daerden, F., Neary, L., and Khayat, A. (2018). The climatology of carbon monoxide and water vapor on Mars as observed by CRISM and modeled by the GEM-Mars general circulation model. Icarus 301, 117–131. \href{https://doi.org/10.1016/j.icarus.2017.09.027}{\nolinkurl{doi:10.1016/j.icarus.2017.09.027}}\par}\vspace{1.5pt}
{\footnotesize\raggedright\hangindent=10pt\hangafter=1\noindent \hypertarget{ref.smithdowney.2008.3}{}Smith-Downey, N. V., Randerson, J. T., and Eiler, J. M. (2008). Molecular hydrogen uptake by soils in forest, desert, and marsh ecosystems in California. Journal of Geophysical Research: Biogeosciences 113, G03037. \href{https://doi.org/10.1029/2008JG000701}{\nolinkurl{doi:10.1029/2008JG000701}}\par}\vspace{1.5pt}
{\footnotesize\raggedright\hangindent=10pt\hangafter=1\noindent \hypertarget{ref.soffientino.2006.3}{}Soffientino, B., Spivack, A. J., Smith, D. C., Roggenstein, E. B., and D'Hondt, S. (2006). A versatile and sensitive tritium-based radioassay for measuring hydrogenase activity in aquatic sediments. Journal of Microbiological Methods 66(1), 136–146. \href{https://doi.org/10.1016/j.mimet.2005.11.004}{\nolinkurl{doi:10.1016/j.mimet.2005.11.004}}\par}\vspace{1.5pt}
{\footnotesize\raggedright\hangindent=10pt\hangafter=1\noindent \hypertarget{ref.soom.2025.3}{}Soom, S., Moning, S. U., Cook, G. M., Lingford, J. P., Kropp, A., Tran, S., et~al. (2025). ATP synthesis driven by atmospheric hydrogen concentrations. Proceedings of the National Academy of Sciences of the USA 122(30), e2506353122. \href{https://doi.org/10.1073/pnas.2506353122}{\nolinkurl{doi:10.1073/pnas.2506353122}}\par}\vspace{1.5pt}
{\footnotesize\raggedright\hangindent=10pt\hangafter=1\noindent \hypertarget{ref.spacek.2026a.3}{}Spacek, J., Abraham, C. A., and Benner, S. A. (2026a). A technical reanalysis of the Viking carbon assimilation–pyrolytic release experiment. arXiv preprint arXiv:2610.30368 [astro-ph.IM]. \href{https://doi.org/10.48550/arXiv.2610.30368}{\nolinkurl{doi:10.48550/arXiv.2610.30368}}\par}\vspace{1.5pt}
{\footnotesize\raggedright\hangindent=10pt\hangafter=1\noindent \hypertarget{ref.spacek.2026b.3}{}Spacek, J., Alpern, H., Dineen, T., Petkowski, J. J., Rizzo, G., Benner, S. A., et~al. (2026b). IMPRESS: a planetary penetrator network for astrobiology, prospecting, and exploration of Mars. Astrobiology 26(9), 688–699. \href{https://doi.org/10.1177/15311074261471218}{\nolinkurl{doi:10.1177/15311074261471218}}\par}\vspace{1.5pt}
{\footnotesize\raggedright\hangindent=10pt\hangafter=1\noindent \hypertarget{ref.spohn.2024.3}{}Spohn, T., Müller, N., Knollenberg, J., Grott, M., Golombek, M. P., Plesa, A.-C., et~al. (2024). Mars soil temperature and thermal properties from InSight HP3 data. Geophysical Research Letters 51, e2024GL108600. \href{https://doi.org/10.1029/2024GL108600}{\nolinkurl{doi:10.1029/2024GL108600}}\par}\vspace{1.5pt}
{\footnotesize\raggedright\hangindent=10pt\hangafter=1\noindent \hypertarget{ref.stamenkovic.2018.3}{}Stamenković, V., Ward, L. M., Mischna, M., and Fischer, W. W. (2018). O\textsubscript{2} solubility in Martian near-surface environments and implications for aerobic life. Nature Geoscience 11(12), 905–909. \href{https://doi.org/10.1038/s41561-018-0243-0}{\nolinkurl{doi:10.1038/s41561-018-0243-0}}\par}\vspace{1.5pt}
{\footnotesize\raggedright\hangindent=10pt\hangafter=1\noindent \hypertarget{ref.stevenson.2015.3}{}Stevenson, A., Cray, J. A., Williams, J. P., Santos, R., Sahay, R., Neuenkirchen, N., et~al. (2015). Is there a common water-activity limit for the three domains of life? The ISME Journal 9(6), 1333–1351. \href{https://doi.org/10.1038/ismej.2014.219}{\nolinkurl{doi:10.1038/ismej.2014.219}}\par}\vspace{1.5pt}
{\footnotesize\raggedright\hangindent=10pt\hangafter=1\noindent \hypertarget{ref.stevenson.2017a.3}{}Stevenson, A., Hamill, P. G., O'Kane, C. J., Kminek, G., Rummel, J. D., Voytek, M. A., et~al. (2017a). \textit{Aspergillus penicillioides} differentiation and cell division at 0.585 water activity. Environmental Microbiology 19(2), 687–697. \href{https://doi.org/10.1111/1462-2920.13597}{\nolinkurl{doi:10.1111/1462-2920.13597}}\par}\vspace{1.5pt}
{\footnotesize\raggedright\hangindent=10pt\hangafter=1\noindent \hypertarget{ref.stevenson.2017b.3}{}Stevenson, A., Hamill, P. G., Medina, Á., Kminek, G., Rummel, J. D., Dijksterhuis, J., et~al. (2017b). Glycerol enhances fungal germination at the water-activity limit for life. Environmental Microbiology 19(3), 947–967. \href{https://doi.org/10.1111/1462-2920.13530}{\nolinkurl{doi:10.1111/1462-2920.13530}}\par}\vspace{1.5pt}
{\footnotesize\raggedright\hangindent=10pt\hangafter=1\noindent \hypertarget{ref.stoker.2021.3}{}Stoker, C., Blank, J. G., Boston, P., Chou, L., DasSarma, S., Eigenbrode, J., et~al. (2021). We Should Search for Extant Life on Mars in This Decade. Bulletin of the AAS 53(4), whitepaper 112. \href{https://doi.org/10.3847/25c2cfeb.36ef5e33}{\nolinkurl{doi:10.3847/25c2cfeb.36ef5e33}}\par}\vspace{1.5pt}
{\footnotesize\raggedright\hangindent=10pt\hangafter=1\noindent \hypertarget{ref.stolper.2010.3}{}Stolper, D. A., Revsbech, N. P., and Canfield, D. E. (2010). Aerobic growth at nanomolar oxygen concentrations. Proceedings of the National Academy of Sciences of the USA 107(44), 18755–18760. \href{https://doi.org/10.1073/pnas.1013435107}{\nolinkurl{doi:10.1073/pnas.1013435107}}\par}\vspace{1.5pt}
{\footnotesize\raggedright\hangindent=10pt\hangafter=1\noindent \hypertarget{ref.thrash.2010.3}{}Thrash, J. C., Pollock, J., Torok, T., and Coates, J. D. (2010). Description of the novel perchlorate-reducing bacteria \textit{Dechlorobacter hydrogenophilus} gen. nov., sp. nov. and \textit{Propionivibrio militaris}, sp. nov. Applied Microbiology and Biotechnology 86(1), 335–343. \href{https://doi.org/10.1007/s00253-009-2336-6}{\nolinkurl{doi:10.1007/s00253-009-2336-6}}\par}\vspace{1.5pt}
{\footnotesize\raggedright\hangindent=10pt\hangafter=1\noindent \hypertarget{ref.trainer.2019.1}{}Trainer, M. G. (2019). Volume mixing ratios of major atmospheric components on Mars as measured by MSL/SAM [data set]. Harvard Dataverse. \href{https://doi.org/10.7910/DVN/CVUOWW}{\nolinkurl{doi:10.7910/DVN/CVUOWW}}\par}\vspace{1.5pt}
{\footnotesize\raggedright\hangindent=10pt\hangafter=1\noindent \hypertarget{ref.trainer.2019.3}{}Trainer, M. G., Wong, M. H., McConnochie, T. H., Franz, H. B., Atreya, S. K., Conrad, P. G., et~al. (2019). Seasonal variations in atmospheric composition as measured in Gale crater, Mars. Journal of Geophysical Research: Planets 124, 3000–3024. \href{https://doi.org/10.1029/2019JE006175}{\nolinkurl{doi:10.1029/2019JE006175}}\par}\vspace{1.5pt}
{\footnotesize\raggedright\hangindent=10pt\hangafter=1\noindent \hypertarget{ref.tribbia.2026.3}{}Tribbia, D. Z., Lebre, P. H., Vázquez-Campos, X., Ray, A. E., Laird, T., Machado de Lima, N., et~al. (2026). Trace gas oxidation supports sub-surface microbial communities across Namib Desert fog and aridity gradients. Applied and Environmental Microbiology 92(8), e00265-26. \href{https://doi.org/10.1128/aem.00265-26}{\nolinkurl{doi:10.1128/aem.00265-26}}\par}\vspace{1.5pt}
{\footnotesize\raggedright\hangindent=10pt\hangafter=1\noindent \hypertarget{ref.trojan.2021.3}{}Trojan, D., Garcia-Robledo, E., Meier, D. V., Hausmann, B., Revsbech, N. P., Eichorst, S. A., et~al. (2021). Microaerobic lifestyle at nanomolar O\textsubscript{2} concentrations mediated by low-affinity terminal oxidases in abundant soil bacteria. mSystems 6(4), e00250-21. \href{https://doi.org/10.1128/mSystems.00250-21}{\nolinkurl{doi:10.1128/mSystems.00250-21}}\par}\vspace{1.5pt}
{\footnotesize\raggedright\hangindent=10pt\hangafter=1\noindent \hypertarget{ref.turner.2016.3}{}Turner, A. M., Abplanalp, M. J., and Kaiser, R. I. (2016). Mechanistic studies on the radiolytic decomposition of perchlorates on the Martian surface. The Astrophysical Journal 820(2), 127. \href{https://doi.org/10.3847/0004-637X/820/2/127}{\nolinkurl{doi:10.3847/0004-637X/820/2/127}}\par}\vspace{1.5pt}
{\footnotesize\raggedright\hangindent=10pt\hangafter=1\noindent \hypertarget{ref.weiss.2000.3}{}Weiss, B. P., Yung, Y. L., and Nealson, K. H. (2000). Atmospheric energy for subsurface life on Mars? Proceedings of the National Academy of Sciences of the USA 97(4), 1395–1399. \href{https://doi.org/10.1073/pnas.030538097}{\nolinkurl{doi:10.1073/pnas.030538097}}\par}\vspace{1.5pt}
{\footnotesize\raggedright\hangindent=10pt\hangafter=1\noindent \hypertarget{ref.xie.2009.3}{}Xie, X., Li, Y., Liu, Z.-Q., Haruta, M., and Shen, W. (2009). Low-temperature oxidation of CO catalysed by Co\textsubscript{3}O\textsubscript{4} nanorods. Nature 458(7239), 746–749. \href{https://doi.org/10.1038/nature07877}{\nolinkurl{doi:10.1038/nature07877}}\par}\vspace{1.5pt}
{\footnotesize\raggedright\hangindent=10pt\hangafter=1\noindent \hypertarget{ref.yagi.2013.2}{}Yagi, T., and Higuchi, Y. (2013). Studies on hydrogenase. Proceedings of the Japan Academy, Series B 89(1), 16–33. \href{https://doi.org/10.2183/pjab.89.16}{\nolinkurl{doi:10.2183/pjab.89.16}}\par}\vspace{1.5pt}
{\footnotesize\raggedright\hangindent=10pt\hangafter=1\noindent \hypertarget{ref.yen.2000.3}{}Yen, A. S., Kim, S. S., Hecht, M. H., Frant, M. S., and Murray, B. (2000). Evidence that the reactivity of the martian soil is due to superoxide ions. Science 289(5486), 1909–1912. \href{https://doi.org/10.1126/science.289.5486.1909}{\nolinkurl{doi:10.1126/science.289.5486.1909}}\par}\vspace{1.5pt}
{\footnotesize\raggedright\hangindent=10pt\hangafter=1\noindent \hypertarget{ref.yonemura.1999.3}{}Yonemura, S., Kawashima, S., and Tsuruta, H. (1999). Continuous measurements of CO and H\textsubscript{2} deposition velocities onto an andisol: uptake control by soil moisture. Tellus B 51(3), 688–700. \href{https://doi.org/10.3402/tellusb.v51i3.16465}{\nolinkurl{doi:10.3402/tellusb.v51i3.16465}}\par}\vspace{1.5pt}
{\footnotesize\raggedright\hangindent=10pt\hangafter=1\noindent \hypertarget{ref.zahnle.2008.3}{}Zahnle, K., Haberle, R. M., Catling, D. C., and Kasting, J. F. (2008). Photochemical instability of the ancient Martian atmosphere. Journal of Geophysical Research: Planets 113, E11004. \href{https://doi.org/10.1029/2008JE003160}{\nolinkurl{doi:10.1029/2008JE003160}}\par}\vspace{1.5pt}
\end{multicols}
\end{document}